\documentclass[%
 aps,                     
 prl,                     
 reprint,                 
 amsmath,amssymb,         
 superscriptaddress,      
 noshowpacs,              
]{revtex4-2}
\usepackage{graphicx}
\usepackage{bm}
\usepackage{amsmath}
\usepackage{multirow}
\usepackage{amssymb}
\usepackage{float}
\usepackage{xcolor}
\definecolor{draftblue}{RGB}{0,70,180}

\usepackage{hyperref}
\hypersetup{
    colorlinks=true,
    linkcolor=black,
    citecolor=black,
    urlcolor=black
}

\NewDocumentCommand{\cN}{}{\mathcal{N}}
\NewDocumentCommand{\sudn}{}{\mathrm{SU^\dagger(\cN)}}

\begin{document}

\title{
  High-$T_c$ Superfluidity of Repulsive Multicomponent Fermions in Optical Lattices
}

 \author{Chan Lin}
\affiliation{ Guangdong Provincial Key Laboratory of Magnetoelectric Physics and Devices; School of Physics, Sun\ Yat-sen\ University, Guangzhou, Guangdong, 510275, China}

\author{Qing Sun}
\email[Corresponding author: ]{sunqing@cnu.edu.cn}
\affiliation{Department of Physics, Capital\ Normal\ University, Beijing, 100048, China}

\author{W\'ei W\'u}
\email[Corresponding author: ]{wuwei69@mail.sysu.edu.cn}
\affiliation{ Guangdong Provincial Key Laboratory of Magnetoelectric Physics and Devices; School of Physics, Sun\ Yat-sen\ University, Guangzhou, Guangdong, 510275, China}

\preprint{APS/123-QED}

\date{\today}

\begin{abstract}
Realizing superfluid in repulsive fermionic atoms is a long-standing goal of quantum
simulation, but progress has been hindered by the low transition temperature $T_c$,
as which typcially involves small pairing energy scales. Here we introduce
a multi-component, symmetry-broken $\mathrm{SU}^\dagger(\mathcal{N})$ Fermi-Hubbard model in which a large
pairing attraction $V^*$ can emerge between repulsive fermions. At large Hubbard $U$, this pairing scale exhibits
roughly a linear dependence on Hubbard $U$, $V^* \propto -U $ , making it substantially stronger than that of established
pairing mechanisms. Combined with a large number of fermionic components $\cN$, the
enhanced pairing supports an elevated superfluid $T_c$ in three-dimensional optical lattices. We
outline a protocol for realizing an $\mathrm{SU}^\dagger(6)$ model with $^{173}$Yb atoms via
orbital Feshbach resonance, for which a critical temperature of order $T_c\sim 0.1t - 0.2t$
is estimated by cluster dynamical mean-field theory calculations. We determine the dependence
of $T_c$ on key physical parameters and map out the corresponding superfluid
phase diagrams. This work establishes a viable route toward realizing high-$T_c$ superfluid of
repulsive fermionic atoms in optical lattices.
\end{abstract}
\maketitle

\label{sec:introduction}

\textit{Introduction-} Superfluidity represents one of the most striking manifestations of macroscopic quantum
coherence and new quantum states of matter~\cite{andrews1997observation,zwierlein2005vortices}.
In ultracold gases, the realization of Bose-Einstein condensation (BEC) in $^{87}$Rb
and $^{23}$Na~\cite{anderson1995observation,davis1995bose} provided a clean, dilute bosonic superfluid
(SF)~\cite{matthews1999vortices,aboShaeer2001observation}. The fermionic counterpart is more
subtle: fermions cannot condense directly, but they can pair up to form composite particles
that act like bosons~\cite{osheroff1972evidence,leggett1975theoretical}. This pairing route was later
realized in the BCS-BEC crossover with ultracold $^6$Li and $^{40}$K, where Feshbach
resonances tune the interaction from weakly bound Cooper pairs to tightly bound bosonic
molecules~\cite{jochim2003bose,regal2004observation,bourdel2004experimental,chin2004observation,zwierlein2005vortices}.
In parallel, optical lattices have also served as versatile platforms for simulating many
other strongly correlated many-body systems~\cite{jaksch2005cold,lewenstein2007ultracold,bloch2008many,esslinger2010fermi,schafer2020tools},
with bosonic superfluid-to-Mott-insulator transition~\cite{fisher1989boson,greiner2002quantum},
fermionic Mott insulator~\cite{jordens2008mott,schneider2008metallic,taie20126,greif2016site}, and
antiferromagnet~\cite{hart2015observation,mazurenko2017cold,shao2024antiferromagnetic} as landmarks.

\begin{figure}[t]
     \includegraphics[width=0.45\textwidth]{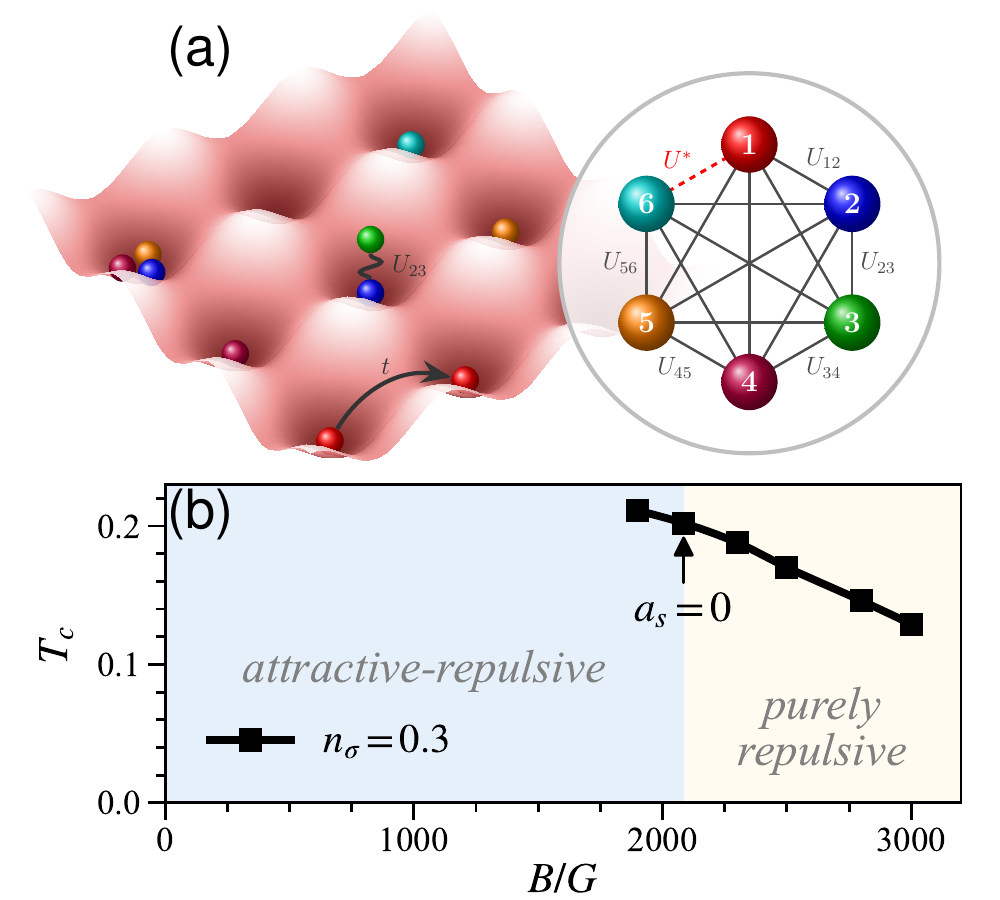}
  \caption{Illustration and SF phase diagram of the $\mathrm{SU}^\dagger(6)$ Fermi-Hubbard model.
    \textbf{(a):} Optical lattice and the Hubbard $U_{\sigma, \sigma^{\prime}}$ configuration. \textbf{(b):}
    Superfluid $T_c/t$ versus magnetic field $B$ on the cubic lattice of $^{173}\mathrm{Yb}$
    with orbital-Feshbach resonance. Arrow indicates where Hubbard $U_{\sigma, \sigma^{\prime}}$ becomes purely
    repulsive($B \gtrsim 2085\text{ G}$). See main text. }
    \label{fig.1}
\end{figure}

Despite this progress, realizing fermion SF with purely
repulsive interactions remains a major challenge in cold-atom
experiments\cite{hofstetter2002high}.
In the repulsive regime, fermion pairing must arise
from an emergent mechanism\cite{kagan2015anomalous}, such as in the $^3$He
superfluidity\cite{osheroff1972evidence,leggett1975theoretical},  the possible ${}^3P_2$ neutron superfluid in neutron
stars\cite{page2011rapid,kumamoto2024kohn}, or  the superconductivity (SC) in cuprate and other unconventional
superconductors. For cuprate SC, it is
believed that the $\mathrm{SU}(2)$ repulsive Hubbard model provides a prototypical
description\cite{scalapino2012common}. In cold atom experiments, optical-lattice simulations of the repulsive
Hubbard model have accessed the antiferromagnetic (AFM), stripe, and very
recently, pseudogap states\cite{paiva2010fermions, mazurenko2017cold,bourgund2025formation,kendrick2026pseudogap}, but the
superfluid phase has not yet been realized. In this model,
AFM correlations are established by the spin exchange energy scale,
$J\sim t^2/U $, which is smaller than the nearest-neighbor (NN) hopping
$t$ at large Hubbard $U$. The
characteristic energies  superconducting (or superfluid) phase induced by the AFM correlations 
can be even smaller\cite{raghu2010superconductivity,qin2020absence}. 
Numerical estimate of
$T_c$, such as those from the cluster dynamical mean-field theory (CDMFT)
simulations, typically give $T_c/t \sim 0.03 - 0.05$ at $U \sim 8t$
\cite{maier2005systematic,walsh2023superconductivity,liu2025interplay} in the context of the quasi-three dimensional (3D)  cuprate materials.
For purely 2D systems, the strong phase fluctuations can further suppress
superfluid scales\cite{emery1995importance}, making the realization of such a superfluid in
optical lattices even more challenging\cite{qin2020absence,chen2026extreme}.

Beyond the material connection to superconductors, realizing superfluid phases of repulsive fermionic
atoms is important in its own right. It would not only add
a distinct member to the taxonomy of quantum fluids, but will also
provide a stringent benchmark for quantum simulation of strongly correlated fermions. This
raises a central question: can a \textit{ purely repulsive } Fermi-Hubbard system
support a robust superfluid phase at temperatures accessible to optical-lattice experiments? Attaining
this goal requires two lines of effort: further lowering the effective $T$
in optical lattices ; while raising the superfluid $T_c/t$ of repulsive fermions.
The latter is the central focus of this work.

Here, we propose that a high-$T_c$ fermionic superfluid can be realized in a repulsive $\sudn$ Hubbard model in optical lattices. Employing
analytic study and determinant quantum Monte Carlo (DQMC) simulation, we show that
a fermionic pairing in one of the scattering channels with enhanced pairing
scales $V^* \sim -U$ can emerge in the system at large Hubbard
$U$. This pairing is robust against changing in dimensionalities $\mathcal{D}$, allowing to
realize superfluid in 3D optical lattice where phase fluctuations are suppressed.
Our CDMFT simulation demonstrate that, combined with large $U \gg t$ and large
component number $\cN \gg 2$, this system supports an enhanced $T_c$. We
propose a realization with $^{173}\mathrm{Yb}$ atoms in the detuned regime of orbital
Feshbach resonance, where a transition temperature of order $T_c\sim 0.1t$--$0.2t$ is plausible
for $\cN \geq 6$. We also outline complementary magnetic-Feshbach route to realized
this superfluid phase based on multicomponent $^{40}\mathrm{K}$ atoms.

\label{sec:methods}
\textit{model and method - } We define the $\cN$-component Fermi-Hubbard model on  optical lattices as,

\vspace{-1em} 
\begin{equation}
\begin{aligned}
    H = &-t \sum_{\langle i, j \rangle, \sigma} (\hat{c}_{i, \sigma}^{\dagger} \hat{c}_{j, \sigma} + \text{h.c.})
      &- \sum_{i, \sigma}  \mu_{\sigma} \hat{n}_{i, \sigma} \\
    &+ \sum_{i} \sum_{1 \le \sigma < \sigma' \le \cN} U_{\sigma, \sigma'} \hat{n}_{i, \sigma} \hat{n}_{i, \sigma'} 
    \end{aligned}
\label{eq:hamil}
\end{equation}
\vspace{-1em} 

where $\hat{c}_{i, \sigma}^{\dagger}$ and $\hat{c}_{i, \sigma}$ represent the creation and annihilation
operators for a fermion of flavor $\sigma \in \{1, \dots, \cN\}$ at
site $i$, while $\hat{n}_{i, \sigma} = \hat{c}_{i, \sigma}^{\dagger} \hat{c}_{i, \sigma}$ denotes the
number operators. $\mu_{\sigma}$ controls the filling factors $n_{\sigma}$ of each fermion flavor
$\sigma$. Without loss of generiality, here we use equal $n_{\sigma} \equiv n$
throughout the paper. The hopping amplitude $t$ serves as the energy unit,
defined here as $t = 1$. The interaction parameters $U_{\sigma, \sigma'}$ explicitly
break $\mathrm{SU}(\cN)$ symmetry. One can assume that the $U_{1, \cN}$ channel has
the smallest repulsion among the $C_N^{2}$ different $U_{\sigma,\sigma'}$ terms,

\begin{equation}
U_{\sigma,\sigma'} = \begin{cases}
U_{\sigma \sigma'}^{m} , & \text{for all pairs } (\sigma,\sigma') \neq (1, \cN), \\
 U^p ,  U^{p} < U_{\sigma \sigma'}^{m}  & \text{for pair } (1, \cN).
\end{cases}
\label{eq:unequalU}
\end{equation}

as illustrated in Fig.~\ref{fig.1}(a). Here all $U_{\sigma,\sigma'} \geq 0$. We
split the $\cN-$ flavor fermions into two types: the $(1,\cN)$ fermions
will form Cooper pairs, hence to be dubbed as ``pairing" flavors, and
all the other flavors as ``mediator'' flavors. Accordingly, $U_{\sigma,\sigma'}$ terms can be
grouped into two categories: $U^{p}$ between pairing flavors, and $U_{\sigma \sigma'}^{m}$ for
repulsion between mediator-mediator flavors, or mediator-pairing flavors. We focus on two types
of Hubbard configurations: one with all equal $U_{\sigma \sigma'}^{m} \equiv U$, and
$U^p \sim 0$ for theoretical investigations and simulating the multi-component $^{40}$K system
(\textit{model A}); and the other one with unequal $U_{\sigma \sigma'}^{m}$, $\mathrm{Max} (
U_{\sigma \sigma'}^{m} ) \equiv U$ and $U^p \sim 0$ (\textit{model B}), as
to simulate the $^{173}$Yb system. We study the problem on 2D square
and 3D cubic lattices at $U \sim W \gg t$. Here $W$
is the bandwidth, e.g., $W=8t/12t$ for square/cubic lattice.

A number of repulsive models have been previously used to explore
SF of fermions in optical lattices \cite{hofstetter2002high,trebst2006dwave,andersen2007magnetic,rosch2008metastable,inaba2012superfluid,isaev2019topological}.
Pairing in those systems typically involves magnetic correlations at strong-coupling
($U \sim W $) \cite{hofstetter2002high,scalapino2012common,trebst2006dwave}, or Kohn-Luttinger mechanism at weak-coupling
($U \ll W$)\cite{kohn1965new,baranov1992superconductivity,inaba2012superfluid, kagan2015anomalous, lake2016rashba,keles2024pairing}
{ in 2D systems}. A distinctive finding of this work is that, as we show below,
at $U\sim W$ and $\cN\gg 2$, Eq.~\ref{eq:hamil} supports a strong-coupling
pairing at large $U$  at 2D or 3D,
opening a route to a higher $T_c$ in optical lattices.

\begin{figure}[t]
    \centering
    \includegraphics[width=0.99\linewidth]{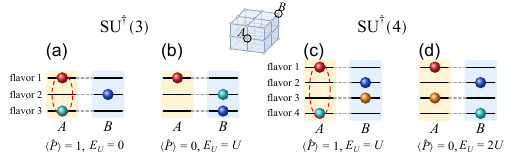}
    \caption{ In the $\sudn$ model, the \textit{(1,$\cN$)} pairing state is  energetically favored
      at low energy. In the atomic limit at half-filling, $n_{\sigma} = 0.5$,
      the paired state in panel \textbf{(a)} has a potential energy lower than
      that of the pair-breaking state in panel \textbf{(b)} by $U$ for the
      $\cN=3$ case. Same scenario also applies to the $\cN=4$ case in panel
      \textbf{(c),(d)}. $\hat{P}$ denotes pair number operator. See also Appendix.}
    \label{fig:pair}
\end{figure}

\begin{figure}[!t]
    \centering
    \includegraphics[width=0.99\linewidth]{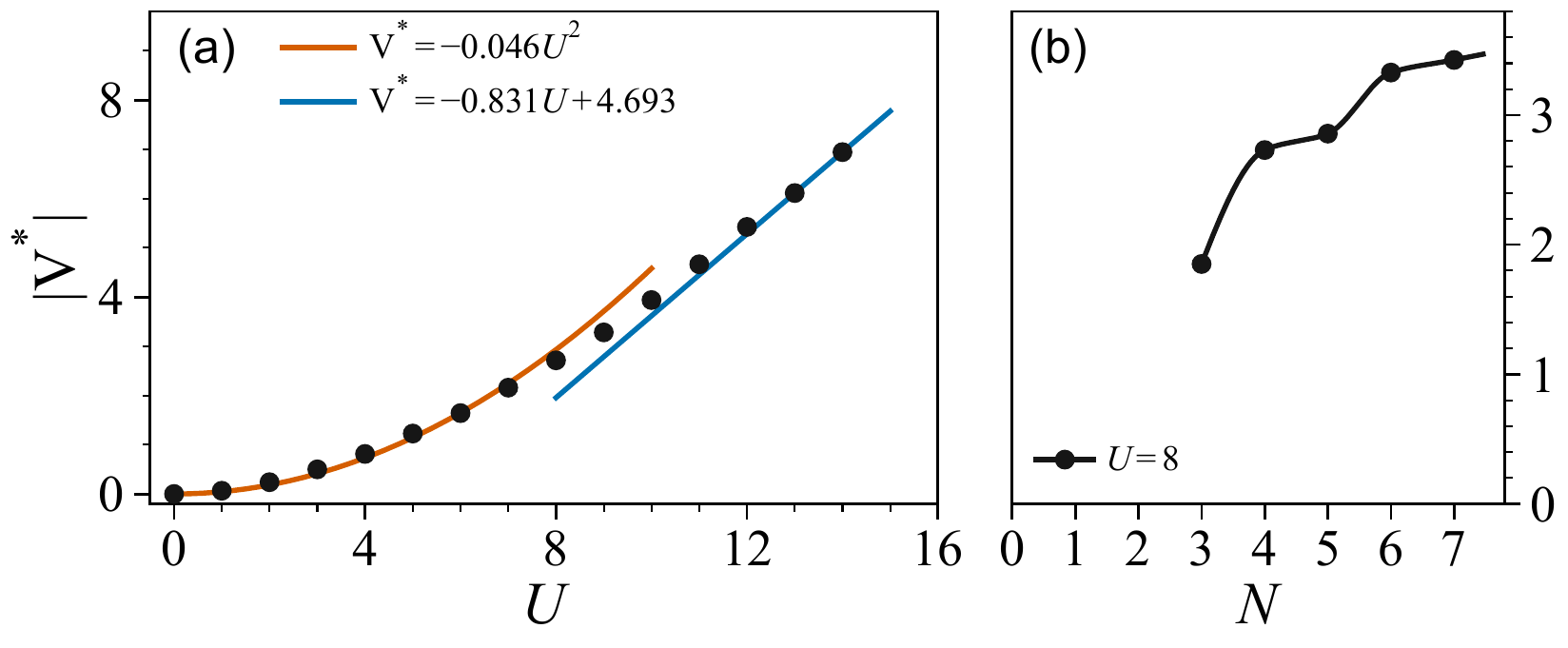}
    \caption{ Magnitude of the effective pairing interaction $|V^*|$ in the $\mathrm{SU}^{\dagger}(\cN)$
      Fermi-Hubbard model on cubic lattice. (a) $|V^*|$ as a function of
      $U/t$ for the $\mathrm{SU}^{\dagger}(\cN=4)$ model. The solid lines are a quadratic fit
      at small $U$, $|V^*|\simeq 0.046U^2$, and a linear fit at large $U$,
      $V^*\simeq -0.831U+4.693$. (b) $|V^*|$ as a function of flavor number $\cN$ at
      $U/t=8$. Here $U_{\sigma, \sigma'} = U$ for $(\sigma, \sigma') \neq (1,\cN)$, and
      $U_{1,\cN} = 0$, namely \textit{model A} is used. The DQMC data are
      obtained at $T=2t$ and $n_{\sigma} = 0.5$.}
    \label{fig:ustar}
\end{figure}
\textit{Low-energy effective model}---Although the target pairing channel $(1,\cN)$ has no direct attractive
interaction in Eq.~\ref{eq:hamil}, the repulsive background can nevertheless generate $(1,\cN)$ pairing,
which is energetically favored in the ground state. This is illustrated for
$\cN=3,4$ in Fig.~\ref{fig:pair}, where the paired configurations have an energy gain
of order $-U$ over the pair-breaking configurations. To gain a more rigorous
analytical insight, we consider the $\cN=3$ case, within \textit{ model A }
type of Hubbard parameters, thus the on-site interaction reads ${H}_{U} = \sum_i
U \hat{n}_{i2}(\hat{n}_{i1} + \hat{n}_{i3})$. At half-filling ($n_1 = n_2 = n_3 =
1/2$), particle--hole symmetry fixes the chemical potentials to $\mu_{1,3} = U/2$ and
$\mu_{2} = U$. Defining the local holon and triplon projectors $\hat{h}_i =
(1 - \hat{n}_{i1})(1 - \hat{n}_{i2})(1 - \hat{n}_{i3})$ and $\hat{t}_i = \hat{n}_{i1} \hat{n}_{i2}
\hat{n}_{i3}$, the full interacting Hamiltonian reads $\hat{H}_{\text{int}} = \sum_i \hat{H}_{U,i} -
\frac{U}{2}(\hat{n}_{i1} + \hat{n}_{i3}) - U \hat{n}_{i2}$ satisfies the exact operator identity
\begin{equation}
\begin{aligned}
\hat{H}_{\mathrm{int}}
={}& \sum_i \left[
    -U\hat{n}_{i1}\hat{n}_{i3}
    +\frac{U}{2}\bigl(\hat{n}_{i1}+\hat{n}_{i3}\bigr)
    \right] \\
 &+ U\sum_i \bigl(\hat{h}_i+\hat{t}_i\bigr) - U N_s .
\end{aligned}
\end{equation}
Discarding the high-energy $\hat{h}_i + \hat{t}_i$ sector in the strong-coupling limit
($U \gg t$), $\hat{H}_{\text{int}}$ becomes an $\mathrm{SU(2)}$ attractive interaction. If we neglect
the mediator dynamics ( $t=0$ for flavor-$2$ fermions), and add back only
the hopping of the pairing components, the resulting effective model takes the
form of an \textit{ attractive} Hubbard model,
\begin{equation}
\begin{aligned}
H_{\mathrm{eff}}\simeq{}&
-t\sum_{\langle i,j\rangle,\sigma=1,3}
(c_{i\sigma}^{\dagger}c_{j\sigma}+\mathrm{H.c.})\\
&-U\sum_i n_{1,i}n_{3,i}
-\sum_{i,\sigma=1,3} \mu_{\sigma} n_{i\sigma}.
\end{aligned}
\label{eq:heff}
\end{equation}

For $\cN>3$, the above mapping does not hold, yet the pairing relation $V^* \propto -U $  generally applies. See alo Appendix.

\textit{DQMC result -} Using numerically exact DQMC, we first examine the $U$
dependence of the effective pairing strength $V^*$ in the $\mathrm{SU^{\dagger}(4)}$ model on
the 3D cubic lattice, as shown in Fig.~\ref{fig:ustar}(a). At weak coupling,
the effective attraction follows a quadratic scaling, $|V^*| \simeq 0.046U^2$, consistent with
a conventional second-order, Kohn--Luttinger-type process. As $U$ increases, the system crosses over
toward a strong-coupling regime in which a linear fit to the large-$U$
data gives $V^* \simeq -0.831U+4.693$. The approximately linear growth of $|V^*|$ with
$U$ is consistent with the atomic-limit analysis of Eq.~\ref{eq:heff}, although the
sizable intercept shows that the relation is not a pure $V^*\propto -U$
law. This may be attributed to the high temperature of DQMC simulations,
where high energy fluctuations are allowed. In Fig.~\ref{fig:ustar}(b), $|V^*|$ is also
shown as a function of the number of fermion components $\cN$, where
a monotonic growth with $\cN$ is clearly visible. These observations suggest a
two-fold route to enhancing the pairing scale: increasing either the repulsive interaction
strength or the number of flavors. Thereafter we will focus mainly on
the large $U$ and $\cN$ regime to study the pairing and superfluidity.
Due to the infamous sign problem of DQMC, the small $T$ regime
with superfluid phase will be instead studied by the CDMFT simulation below.
Before diving into which, we will first investigate the possible experimental realization
of the $\mathrm{ SU^\dagger(\cN)}$ Hubbard model with a large $\cN$.

\begin{table}[!htbp]
\caption{\label{tab:yb_channels}
Scattering lengths and interaction strengths in OFR states of $^{173}$Yb at
the target-channel zero crossing $B_{\mathrm{zero}}=2085$~G. Here $|1\rangle = |g, -\frac{3}{2}\rangle$,
$|2\rangle = |g, -\frac{1}{2}\rangle$, $|3\rangle = |g, \frac{1}{2}\rangle$, $|4\rangle = |g, \frac{3}{2}\rangle$,
$|5\rangle = |g, \frac{5}{2}\rangle$, $|6\rangle = |e, -\frac{5}{2}\rangle$. }
\begin{ruledtabular}
\begin{tabular}{lccc}
Channel & $\Delta m_F$ & $a_s/a_0$
& $U_{\sigma ,\sigma'}/U$ \\
\hline
$(1,6)$ & 1 & 0 & 0 \\
$(2,6)$ & 2 & 117.50 & 0.59 \\
$(3,6)$ & 3 & 153.06 & 0.77 \\
$(4,6)$ & 4 & 170.24 & 0.85 \\
$(5,6)$ & 5 & 180.36 & 0.90 \\
$ (\sigma , \sigma') , [\sigma , \sigma' \neq 6]$ 
& -- & 199.50 & 1.00 \\
\end{tabular}
\end{ruledtabular}
\end{table}

\textit{Realistic $^{173}$Yb Implementation - } We propose that the $\mathrm{ SU^\dagger(\cN)}$
model can be implemented with ultracold $^{173}$Yb atoms in optical
lattice, by harnessing its orbital Feshbach resonance (OFR)~\cite{zhang2015orbital,hofer2015observation}. The
nuclear-spin $I=5/2$ manifold of $^{173}$Yb provides six components with nearly identical
scattering lengths in the electronic ground state ${}^{1}S_{0}$, 
naturally realizing an $\mathrm{SU(N)}$-symmetric system. A key finding here is that the
symmetry breaking $U_{\sigma,\sigma'}$ terms in Eq.~\ref{eq:unequalU} then can be generated in
the far detuned regime of OFR involving the $^{173}$Yb metastable clock state
$|e\rangle={}^3P_0$. Since the ground state $|g\rangle={}^1S_0$ and clock state $|e\rangle={}^3P_0$ states
have different Land\'e $g$ factors, an external magnetic field $B$ can be
used to induce Zeeman shift proportional to $\Delta m_F$ between the two
states, thus allowing the control of scattering lengths.

For a specific $\mathrm{SU^\dagger(6)}$ realization considered here, $\sigma_{1, \ldots, 5}$ can be
mapped to five nuclear-spin projections of $|g\rangle$, while we assign $|e,-5/2\rangle$ to
$\sigma_6$ (Tab.~\ref{tab:yb_channels}). For atoms in ground-ground $|g\rangle$ channels, the mutual repulsion
is determined by the background scattering length $\sim199.50a_0$ which determines the effective
Hubbard parameter $U_{\sigma,\sigma'} = U$ for $\sigma' \neq 6$. For atomic collisions
involving the $|e,-5/2\rangle$ state, \textit{i.e.,} $\sigma' = 6$, the corresponding $s$-wave scattering
lengths are captured by the OFR empirical relation found in experiments~\cite{hofer2015observation},
in the far detuned regime,
\begin{equation}
\label{eq:OFR_as}
a_s(B,\Delta m_F) =219.5a_0\left(1-\frac{1810/\Delta m_F}{B-275/\Delta m_F}
\right)
\end{equation}

where $B = B_{\rm res} \approx 275/\Delta m_F$~ (G) is the resonance field (see
Appendix.~\ref{app:ofr_comparison}). For the designed pairing channel $(\sigma_1,\sigma_6)$, $\Delta m_F=1$.
Imposing $U^p \equiv U_{1,6} \propto a_s(B,1)=0$ yields the zero crossing magnetic
field $B = B_{\rm zero} \approx 2085$~G. At this field, other channels with
$\Delta m_F=2,3,4,5$ have scattering lengths $\sim$ $117.50a_0$, $153.06a_0$, $170.24a_0$, and $180.36a_0$, respectively.
If we assume that $U_{\sigma,\sigma'}/t= {u} \, a_s/a_0$, where $u$ is a
constant, then $U_{\sigma,6} \approx$ $0.59U$, $0.77U$, $0.85U$, and $0.90U$ , respectively for
$\sigma = 2,\ldots,5$, as summarized in Tab.~\ref{tab:yb_channels}. Thus, using the experimentally
accessible OFR of $^{173}$Yb, we can realize a $\mathrm{SU^{\dagger}(6)}$ model with $
0 \leq U^p \ll U^{m}_{\sigma, \sigma'} $.

\begin{figure}[!t]
    \centering
    \includegraphics[width=\linewidth]{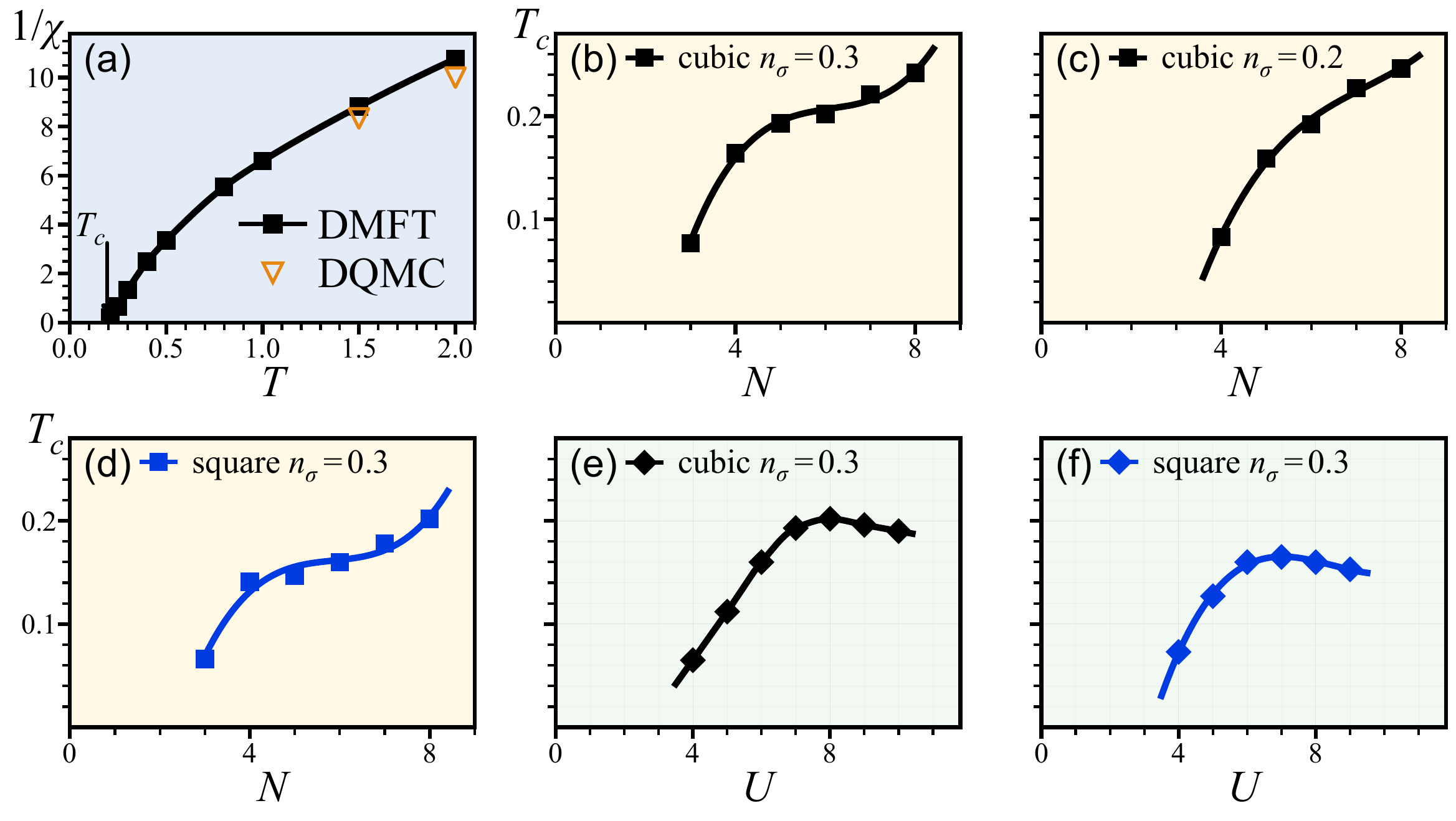}
    \caption{Pairing susceptibility and superfluid phase diagrams. (a) Inverse susceptibility $1/\chi$ versus
      temperature $T/t$ for the $SU^\dagger(\cN=6)$ case on the cubic lattice ($n_{\sigma}
      = 0.3, U = 8t$), where the vanishing of $1/\chi$ defines
      $T_c$. (b)--(d) Superfluid transition temperature $T_c$ as a function of flavor
      number $\cN$ for (b): the cubic lattice at $n_{\sigma} = 0.3, U=8t$,
      (c): cubic lattice at $n_{\sigma} =0.2, U=8t$, and (d): square lattice at
      $n_{\sigma} = 0.3, U=8t$. All three cases show consistent enhancement of $T_c$
      with $\cN$. (e) and (f): $T_c $ versus $U $ for the
      $SU^\dagger(\cN=6)$ model at $n_{\sigma} = 0.3$ on cubic- (e) and square- (f)
      lattice. Here \textit{model B} of Hubbard $U_{\sigma, \sigma'}$ simulating $^{173}$Yb with OFR
      is used, see also Appendix.~\ref{app:ofr_comparison}. The lines are guides to the eye.}
    \label{fig.3}
\end{figure}

\label{sec:results}
\textit{Superfluid phase transition - }
We now employ DMFT to investigate the superfluid critical temperature $T_c$
of the $\sudn$ model designed for the $^{173}$Yb system (\textit{model B}).
The transition temperature $T_c$ is obtained by locating the temperature at which
the inverse pairing susceptibility $1/\chi$ extrapolates to zero, \textit{i.e.,} $1/\chi \rightarrow 0$.
Fig.~\ref{fig.3}(a) shows $1/\chi$ of the $SU^\dagger(6)$ model on the cubic
lattice at $n_\sigma = 0.3$ and $U \equiv \mathrm{Max}(U_{\sigma, \sigma'}) =
8.0t$, from which $T_c \approx 0.2t$ is found.

Using this criterion of $T_c$, we tackle how the critical temperature depends
on flavor number $\cN$ and interaction strength $U$ in Fig.~\ref{fig.3}(b-d). For
two different densities on 3D cubic lattice, $n_{\sigma} = 0.3,0.2$, Fig.~\ref{fig.3}(b-c)
show $T_c$ as a function of $\cN$, where a clear enhancement of
$T_c$ with increasing $\cN$ can be seen. Fig.~\ref{fig.3}(d) further presents $T_c$
versus $\cN$ on the 2D square lattice, where a similar enhancement of
$T_c$ is observed. These results are generally consistent with the DQMC results
for pairing strength shown in Fig.~\ref{fig:ustar}b, where $|V^*|$ displays a growing
tendency with $\cN$ at high temperatures.

It is worth noting that from the analytic perspective in the large-$U$
limit, \textit{i.e.}, as $U/t \rightarrow \infty$, the pairing strength $V^* \sim -U$
has no explicit universal dependence on $\cN$ (see Eq.~\ref{eq:heff}). In the weak-coupling limit, $U \rightarrow 0$, however,  an approximate linear
growth of $V^*$ with $\cN-2$ should be expected at small $U$ ($\cN-2$ is
the number of channels mediating a Kohn--Luttinger-type attraction).
Therefore, the results shown in Fig.~\ref{fig:ustar}(b) and Fig.~\ref{fig.3}(b--d) should be
interpreted as lying between these two $U$ limits: $V^*$ and $T_c$ grow
with $\cN$, but need not follow the conventional weak-coupling Kohn--Luttinger scaling. We
note that other effects may also enhance $T_c$ at large $\cN$, such
as the suppression of density fluctuation. These remain unclear at present and
should be clarified in future studies.

We now investigate the $U$ dependence of $T_c$. We carry out DMFT
calculation while varying $U$ between fermions in the ground states $|g\rangle$, \textit{i.e.},
$U_{\sigma,\sigma'} = U$ for $(\sigma, \sigma' \neq 6)$. Other Hubbard repulsions between
$|g\rangle$ and $|e\rangle$ fermions, namely $U_{\sigma,6} $, are meanwhile scaled proportionally. For
example, at $U=8t$, $U_{2,5} = U_{2,4}=U= 8t$ and $U_{2,6}= 0.59U = 4.72t$,
and when $U=6t$, $U_{2,5} = U_{2,4}= 6t$, $U_{2,6}= 0.59U = 3.54t$ (see
also Tab.~\ref{tab:yb_channels}). Fig.~\ref{fig.3}(e) - \ref{fig.3}(f) shows $T_c$ as a function
of $U$ at fixed filling factor $n_{\sigma}=0.3$ for the 3D cubic and
2D square lattices, respectively. On both lattices, $T_c$ first increases with $U$,
and then saturates at large $U$. A further increase of $U$ in
both cases suppresses $T_c$. This behavior is expected, since overly strong binding
of paired fermions at large $U$ reduces phase coherence of Cooper pairs.
In our single-site DMFT results here, this effect is captured by temporal
fluctuations in the effective impurity model, which ultimately constrain $T_c$. Summarizing the
two plots, at $\cN=6$, the maximum $T_c$ occurs near $U/t \approx 8.0$
with $T_c/t \approx 0.20$ for the cubic lattice, near $U/t \approx 7.0$
with $T_c/t \approx 0.17$ for the square lattice. These $U/t$ range therefore
could serve as optimal starting points for the experimental realization in future experiments.

\begin{figure}[!t]
    \centering
    \includegraphics[width=0.9\linewidth]{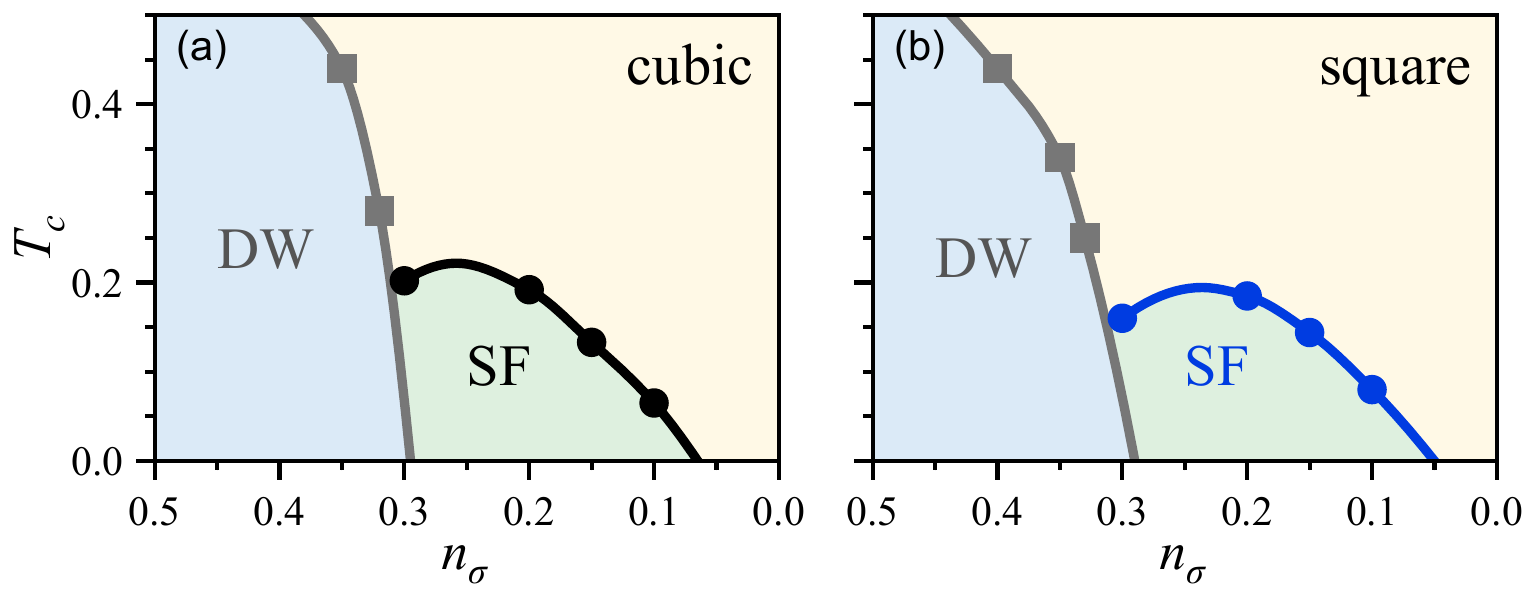}
   \caption{Superfluid phase diagram for the $\mathrm{SU}^\dagger(\cN=6)$ model on (a): cubic lattice and
     (b): square lattice at $U = 8t$. Superfluid (SF) and density wave
     (DW) phase boundaries from DMFT calculations are presented. Here \textit{model B} configuration
     of Hubbard $U_{\sigma,\sigma'}$ simulating $^{173}$Yb with OFR are used.}
    \label{fig:phase}
\end{figure}

\textit{Phase diagram - } We now construct global phase diagrams demonstrating
the critical temperature for superfluidity, and for the competing density-wave (DW) order
at different filling factors $n_{\sigma}$. Unlike the $\mathrm{SU}(2)$ attractive Hubbard model on
bipartite lattices, where the charge-density-wave and superfluid states are degenerate at half-filling,
here the DW order has lower energy than the SF state at
low $T$ near $n_\sigma=1/2$. This DW state is characterized by a staggered
distribution of $n_{i\sigma}$ on the $A$/$B$ sublattices (see Appendix.~\ref{app:cubic_dw_densities}). For
a predominating SF state, $n_{\sigma}$ must therefore deviate from $1/2$. Fig.~\ref{fig:phase}
shows the evolution of the SF and DW transition temperatures as
functions of $n_{\sigma}$: the DW order is rapidly suppressed upon doping,
allowing the SF phase to emerge. In both cases, the optimal
SF $T_c$ is found in vicinity of $n_{\sigma} \in (0.3\sim 0.2) $,
a regime corresponding to $40\% \sim 60 \%$ hole doping, or equivalently
$n_{\sigma} \in (0.7\sim 0.8) $ ($40\% \sim 60 \%$ particle doping).

We now investigate the dependence of $T_c$ on the applied magnetic
field $B$ in the $\mathrm{SU}^\dagger(\cN=6)$ model for a $^{173}$Yb 3D optical lattice.
We assume that the optical lattice is set so that $U=8t$ at
$B_{\mathrm{zero}} \approx 2085\,\mathrm{G}$. With varing $B$, the scattering length $a_s$ and hence
$U_{\sigma,\sigma'}$ will change according to Eq.~\ref{eq:OFR_as}, which eventally affect $T_c$. The
DMFT result is summarized in Fig.~\ref{fig.1}(b). In the purely repulsive regime,
all $U_{\sigma, \sigma'} \geq 0$ for $B > B_{\mathrm{zero}}$, and the repulsive
$U_{1,\cN}$ increases with $B$, yet a sizable $T_c$ can still be maintained.
For example, $T_c/t \approx 0.13$ is obtained at $B=3000\,\mathrm{G}$ that corresponds to
$U_{1,\cN} = 2.96 t$.

\begin{figure}[!t]
    \centering
    \includegraphics[width=0.8\linewidth]{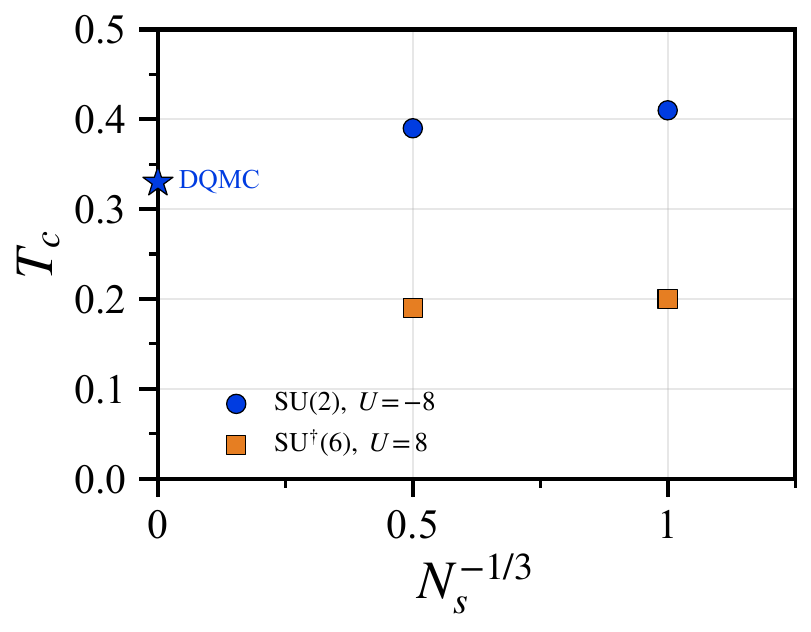}
   \caption{{Dependence of $T_c$ on cluster size $N_s$ in CDMFT. Circles: $\mathrm{SU}(2)$
     attractive Hubbard model at $U=-8t$, $n_{\sigma} = 0.25$. Squares: $\mathrm{SU}^\dagger(\cN=6)$ model at
     $U=8t$, $n_{\sigma} = 0.3$. The star denotes the DQMC $T_c$ in the
     thermodynamic limit for the attractive Hubbard model, which is taken from Ref.~\cite{sewer2002quantum}.}}
    \label{fig:tcvsl}
\end{figure}

DMFT becomes exact in the limit of infinite dimension $\mathcal{D} \rightarrow \infty$,
with corrections decreasing as $\mathcal{D}$ or coordination number increases. We therefore
study the cluster-size dependence of $T_c$ in Fig.~\ref{fig:tcvsl}. Because of the
sign problem of impurity solver, only a very limited range of small
$N_s$ is accessible for the $\sudn$ model, so a controlled finite-size extrapolation
is not possible. For comparison, the same figure shows the $\mathrm{SU}(2)$ attractive
Hubbard model at $U=-8t$, which is sign-problem-free. Single-site DMFT gives $T_c\approx 0.41t$,
whereas numerically exact DQMC in the thermodynamic limit yields $T_c\approx 0.33t$, an
overestimate of about $24\%$~\cite{sewer2002quantum}. If a comparable fractional overestimate applies to
the $\mathrm{SU}^\dagger(\cN=6)$ model, a $T_c$ of order of $T_c\sim 0.15t$ is a
more conservative estimate than the single-site value $T_c\approx 0.20t$. We therefore quote
the broader range $T_c\sim 0.1t$--$0.2t$ for the estimate of $T_c$ at $U=8t$,
$n_{\sigma} = 0.3$. For both models, The $2\times 2\times 2$ CDMFT gives
a $T_c$ slightly below that of the single-site DMFT.

\textit{Discussions - } The proposed $\sudn$ model naturally accommodate multi-component repulsive
fermionic atoms in experiments. In $^{173}$Yb, the nuclear spin $I=5/2$ provides
$\cN=6$ nearly degenerate ground-state flavors, in which $\mathrm{SU}(6)$ Mott insulator states
and antiferromagnetic correlations have already been realized via large-spin Pomeranchuk cooling
in 3D, 2D, or 1D optical lattices \cite{taie20126,hofrichter2016direct,tusi2022flavour,taie2022observation}.
Those experiments can reach effective temperatures down to $T/t \sim 0.1$--$0.2$,
placing the proposed superfluid regime within experimentally relevant $T$ scales. Very
recently, a new entropy-reduction strategy has pushed optical-lattice Hubbard simulators into
the regime of $T/t \sim 0.05$--$0.1$ \cite{xu2025neutral,kendrick2026pseudogap}. Transferring such protocols to
$^{173}$Yb optical lattices, and specifically to a $g$--$e$ mixture system, is a
promising next step for achieving the proposed superfluidity.

It is worthy noting that although our proposal employs the OFR between
the $^{1}S_0$ ground state and the $^{3}P_0$ clock state, this OFR is
used only to tune a near-zero-crossing channel so that $U_{1,\cN} $ are
small. Consequently, the system operates far from the resonance poles. This far-detuned
regime is favorable for suppressing near-resonant losses in optical lattices~\cite{hofer2015observation,scazza2014observation}. A
complementary route to realizing  an $\mathrm{SU}^{\dagger}(4)$ ( or with  $\cN >4$ ) interaction structure in a multi-component
$^{40}\mathrm{K}$ mixture using magnetic Feshbach resonances is discussed in Appendix.

On the theoretical side, fermionic superfluidity emerging from strong repulsion is
a quantum many-body problem that currently lacks exact solutions. CDMFT treats temporal
fluctuations and short-ranged spatial correlations exactly, but handles long-ranged correlations at the
mean-field level, and can therefore overestimate $T_c$. In 3D, spatial fluctuations are
weaker and a finite $T_c$ of order $\sim 0.1t$ remains plausible, as
suggested by the attractive-Hubbard benchmark in Fig.~\ref{fig:tcvsl}. In the 2D cases,
however, the Berezinskii--Kosterlitz--Thouless nature of the transition may make $T_c$ significantly lower
than the DMFT values.
 
We emphasize that our proposal is not meant to capture every detail
of a realistic experimental implementation, nor should our predictions for the superfluid
$T_c$ be regarded as quantatively precise. Our primary point is that the
calculations here establish the robustness of this strong-coupling mechanism across wide variations
in interaction strength $U$, filling factors $n_{\sigma}$, dimensionality $\mathcal{D}$, alongside a
coherent trend toward an enhanced $T_c$ at large fermion flavors $\cN$. Together,
these features offer substantially greater experimental flexibility than previously established mechanisms for
realizing repulsive-fermion superfluidity in optical lattices. We therefore view this framework as
a concrete pathway toward obverving a new quantum liquid state: an emergent
fermionic superfluid of repulsive cold atoms.




\textit{Conclusion -- } We have proposed a route to superfluidity emerging from
purely repulsive fermions in optical lattices. Employing DQMC and DMFT simulation, we
find that the $\sudn$ Hubbard model supports a substantially enhanced pairing scale
at large $U$ and $\cN$, and hence, enhanced superfluid transition $T_c$. A
$^{173}$Yb orbital-Feshbach implementation offers a concrete experimental path in optical lattices at
three dimensions, and possibly two dimensions toward realizing such quantum liquid state.

\begin{acknowledgments}
\textit{Acknowledgments - } This work is supported by the National Natural Science
Foundation of China (Grants No.12274472, No. 12494594, No.12375017). We also thank the support
from the Research Center for Magnetoelectric Physics of Guangdong Province (Grants No.
2026B1212170049) and Guangdong Provincial Quantum Science Strategic Initiative (Grant No. GDZX2401010).
\end{acknowledgments}

\bibliography{apssamp}

@article{fisher1989boson,
  title={Boson localization and the superfluid-insulator transition},
  author={Fisher, Matthew PA and Weichman, Peter B and Grinstein, Geoffrey and Fisher, Daniel S},
  journal={Physical Review B},
  volume={40},
  number={1},
  pages={546},
  year={1989},
  publisher={APS}
}

@article{walsh2023superconductivity,
  title={Superconductivity in the two-dimensional Hubbard model with cellular dynamical mean-field theory: A quantum impurity model analysis},
  author={Walsh, Caitlin and Charlebois, M and S{\'e}mon, P and Tremblay, A-MS and Sordi, Giovanni},
  journal={Physical Review B},
  volume={108},
  number={7},
  pages={075163},
  year={2023},
  publisher={APS}
}

@article{greif2016site,
  title={Site-resolved imaging of a fermionic Mott insulator},
  author={Greif, Daniel and Parsons, Maxwell F and Mazurenko, Anton and Chiu, Christie S and Blatt, Sebastian and Huber, Florian and Ji, Geoffrey and Greiner, Markus},
  journal={Science},
  volume={351},
  number={6276},
  pages={953--957},
  year={2016},
  publisher={American Association for the Advancement of Science}
}

@article{bourdel2004experimental,
  title={Experimental study of the BEC-BCS crossover region in lithium 6},
  author={Bourdel, Thomas and Khaykovich, Lev and Cubizolles, Julien and Zhang, Jun and Chevy, Fr{\'e}d{\'e}ric and Teichmann, M and Tarruell, L and Kokkelmans, SJJMF and Salomon, Christophe},
  journal={Physical Review Letters},
  volume={93},
  number={5},
  pages={050401},
  year={2004},
  publisher={APS}
}

@article{jochim2003bose,
  title={Bose-Einstein condensation of molecules},
  author={Jochim, Selim and Bartenstein, Markus and Altmeyer, Alexander and Hendl, Gerhard and Riedl, Stefan and Chin, Cheng and Hecker Denschlag, J and Grimm, Rudolf},
  journal={Science},
  volume={302},
  number={5653},
  pages={2101--2103},
  year={2003},
  publisher={American Association for the Advancement of Science}
}

@article{andrews1997observation,
  title={Observation of interference between two Bose condensates},
  author={Andrews, MR and Townsend, CG and Miesner, H-J and Durfee, DS and Kurn, DM and Ketterle, W},
  journal={Science},
  volume={275},
  number={5300},
  pages={637--641},
  year={1997},
  publisher={American Association for the Advancement of Science}
}

@article{bloch2008many,
  title={{Many-body physics with ultracold gases}},
  author={Bloch, Immanuel and Dalibard, Jean and Zwerger, Wilhelm},
  journal={Reviews of Modern Physics},
  volume={80},
  number={3},
  pages={885--964},
  year={2008},
  publisher={APS},
  doi={10.1103/RevModPhys.80.885},
}

@article{esslinger2010fermi,
  title={{Fermi-Hubbard physics with atoms in an optical lattice}},
  author={Esslinger, Tilman},
  journal={Annu. Rev. Condens. Matter Phys.},
  volume={1},
  number={1},
  pages={129--152},
  year={2010},
  publisher={Annual Reviews},
  doi={10.1146/annurev-conmatphys-070909-104059},
}

@article{jaksch2005cold,
  title={{The cold atom Hubbard toolbox}},
  author={Jaksch, Dieter and Zoller, Peter},
  journal={Annals of Physics},
  volume={315},
  number={1},
  pages={52--79},
  year={2005},
  publisher={Elsevier},
  doi={10.1016/j.aop.2004.09.010},
}

@article{lewenstein2007ultracold,
  title={{Ultracold atomic gases in optical lattices: mimicking condensed matter physics and beyond}},
  author={Lewenstein, Maciej and Sanpera, Anna and Ahufinger, Veronica and Damski, Bogdan and Sen, Aditi and Sen, Ujjwal},
  journal={Advances in Physics},
  volume={56},
  number={2},
  pages={243--379},
  year={2007},
  publisher={Taylor \& Francis},
  doi={10.1080/00018730701223200},
}

@article{taie2022observation,
  title={{Observation of antiferromagnetic correlations in an ultracold $\mathrm{SU}(N)$ Hubbard model}},
  author={Taie, Shintaro and Ibarra-Garc{\'\i}a-Padilla, Eduardo and Nishizawa, Naoki and Takasu, Yosuke and Kuno, Yoshihito and Wei, Hao-Tian and Scalettar, Richard T and Hazzard, Kaden RA and Takahashi, Yoshiro},
  journal={Nature Physics},
  volume={18},
  number={11},
  pages={1356--1361},
  year={2022},
  publisher={Nature Publishing Group UK London},
  doi={10.1038/s41567-022-01725-6},
}

@article{tusi2022flavour,
  title={{Flavour-selective localization in interacting lattice fermions}},
  author={Tusi, Daniele and Franchi, Lorenzo and Livi, Lorenzo Francesco and Baumann, Karla and Benedicto Orenes, D and Del Re, Lorenzo and Barfknecht, Rafael Emilio and Zhou, T-W and Inguscio, Massimo and Cappellini, Giacomo and others},
  journal={Nature Physics},
  volume={18},
  number={10},
  pages={1201--1205},
  year={2022},
  publisher={Nature Publishing Group UK London},
  doi={10.1038/s41567-022-01726-5},
}

@article{hofer2015observation,
  title={{Observation of an orbital interaction-induced Feshbach resonance in $^{173}\mathrm{Yb}$}},
  author={H{\"o}fer, Moritz and Riegger, Luis and Scazza, Francesco and Hofrichter, Christian and Fernandes, DR and Parish, MM and Levinsen, J and Bloch, Immanuel and F{\"o}lling, Simon},
  journal={Physical Review Letters},
  volume={115},
  number={26},
  pages={265302},
  year={2015},
  publisher={APS},
  doi={10.1103/PhysRevLett.115.265302},
}

@article{taie20126,
  title={{An $\mathrm{SU}(6)$ Mott insulator of an atomic Fermi gas realized by large-spin Pomeranchuk cooling}},
  author={Taie, Shintaro and Yamazaki, Rekishu and Sugawa, Seiji and Takahashi, Yoshiro},
  journal={Nature Physics},
  volume={8},
  number={11},
  pages={825--830},
  year={2012},
  publisher={Nature Publishing Group UK London},
  doi={10.1038/nphys2430},
}

@article{hofstetter2002high,
  title={{High-temperature superfluidity of fermionic atoms in optical lattices}},
  author={Hofstetter, Walter and Cirac, J Ignacio and Zoller, Peter and Demler, Eugene and Lukin, Mikhail D},
  journal={Physical Review Letters},
  volume={89},
  number={22},
  pages={220407},
  year={2002},
  publisher={APS},
  doi={10.1103/PhysRevLett.89.220407},
}

@article{maier2005systematic,
  title={{Systematic study of $d$-wave superconductivity in the 2D repulsive Hubbard model}},
  author={Maier, Th A and Jarrell, M and Schulthess, TC and Kent, PRC and White, JB},
  journal={Physical Review Letters},
  volume={95},
  number={23},
  pages={237001},
  year={2005},
  publisher={APS},
  doi={10.1103/PhysRevLett.95.237001},
}

@article{zwierlein2005vortices,
  title={{Vortices and superfluidity in a strongly interacting Fermi gas}},
  author={Zwierlein, Martin W and Abo-Shaeer, Jamil R and Schirotzek, Andre and Schunck, Christian H and Ketterle, Wolfgang},
  journal={Nature},
  volume={435},
  number={7045},
  pages={1047--1051},
  year={2005},
  publisher={Nature Publishing Group UK London},
  doi={10.1038/nature03858},
}

@article{scalapino2012common,
  title={{A common thread: The pairing interaction for unconventional superconductors}},
  author={Scalapino, Douglas J},
  journal={Reviews of Modern Physics},
  volume={84},
  number={4},
  pages={1383--1417},
  year={2012},
  publisher={APS},
  doi={10.1103/RevModPhys.84.1383},
}

@article{schafer2020tools,
  title={{Tools for quantum simulation with ultracold atoms in optical lattices}},
  author={Sch{\"a}fer, Florian and Fukuhara, Takeshi and Sugawa, Seiji and Takasu, Yosuke and Takahashi, Yoshiro},
  journal={Nature Reviews Physics},
  volume={2},
  number={8},
  pages={411--425},
  year={2020},
  publisher={Nature Publishing Group UK London},
  doi={10.1038/s42254-020-0195-3},
}

@article{georges1996dynamical,
  title={{Dynamical mean-field theory of strongly correlated fermion systems and the limit of infinite dimensions}},
  author={Georges, Antoine and Kotliar, Gabriel and Krauth, Werner and Rozenberg, Marcelo J},
  journal={Reviews of Modern Physics},
  volume={68},
  number={1},
  pages={13},
  year={1996},
  publisher={APS},
  doi={10.1103/RevModPhys.68.13},
}

@article{blankenbecler1981monte,
  title={{Monte Carlo calculations of coupled boson-fermion systems. I}},
  author={Blankenbecler, Richard and Scalapino, DJ and Sugar, RL},
  journal={Physical Review D},
  volume={24},
  number={8},
  pages={2278},
  year={1981},
  publisher={APS},
  doi={10.1103/PhysRevD.24.2278},
}

@article{baranov1992superconductivity,
  title={{Superconductivity and superfluidity in Fermi systems with repulsive interactions}},
  author={Baranov, MA and Chubukov, AV and Yu. Kagan, M},
  journal={International Journal of Modern Physics B},
  volume={6},
  number={14},
  pages={2471--2497},
  year={1992},
  publisher={World Scientific},
  doi={10.1142/s0217979292001249},
}

@article{raghu2010superconductivity,
  title={{Superconductivity in the repulsive Hubbard model: An asymptotically exact weak-coupling solution}},
  author={Raghu, S and Kivelson, SA and Scalapino, DJ},
  journal={Physical Review B},
  volume={81},
  number={22},
  pages={224505},
  year={2010},
  publisher={APS},
  doi={10.1103/PhysRevB.81.224505},
}

@article{kohn1965new,
  title={{New mechanism for superconductivity}},
  author={Kohn, W and Luttinger, JM},
  journal={Physical Review Letters},
  volume={15},
  number={12},
  pages={524},
  year={1965},
  publisher={APS},
  doi={10.1103/PhysRevLett.15.524},
}

@article{regal2004observation,
  title={{Observation of resonance condensation of fermionic atom pairs}},
  author={Regal, CA and Greiner, Markus and Jin, Deborah S},
  journal={Physical Review Letters},
  volume={92},
  number={4},
  pages={040403},
  year={2004},
  publisher={APS},
  doi={10.1103/PhysRevLett.92.040403},
}

@article{chin2004observation,
  title={{Observation of the pairing gap in a strongly interacting Fermi gas}},
  author={Chin, C and Bartenstein, M and Altmeyer, A and Riedl, S and Jochim, S and Denschlag, J Hecker and Grimm, R},
  journal={Science},
  volume={305},
  number={5687},
  pages={1128--1130},
  year={2004},
  publisher={American Association for the Advancement of Science},
  doi={10.1126/science.1100818},
}

@article{schneider2008metallic,
  title={{Metallic and insulating phases of repulsively interacting fermions in a 3D optical lattice}},
  author={Schneider, U and Hackermuller, L and Will, S and Best, Th and Bloch, Immanuel and Costi, Th A and Helmes, RW and Rasch, D and Rosch, A},
  journal={Science},
  volume={322},
  number={5907},
  pages={1520--1525},
  year={2008},
  publisher={American Association for the Advancement of Science},
  doi={10.1126/science.1165449},
}

@article{qin2020absence,
  title={Absence of superconductivity in the pure two-dimensional {Hubbard} model},
  author={Qin, Mingpu and Chung, Chia-Min and Shi, Hao and Vitali, Ettore
          and Hubig, Claudius and Schollw{\"o}ck, Ulrich and White, Steven R.
          and Zhang, Shiwei and {Simons Collaboration on the Many-Electron Problem}},
  journal={Physical Review X},
  volume={10},
  number={3},
  pages={031016},
  year={2020},
  publisher={APS},
  doi={10.1103/PhysRevX.10.031016}
}

@article{scazza2014observation,
  title={{Observation of two-orbital spin-exchange interactions with ultracold $\mathrm{SU}(N)$-symmetric fermions}},
  author={Scazza, Francesco and Hofrichter, Christian and H{\"o}fer, Moritz and De Groot, Piere C and Bloch, Immanuel and F{\"o}lling, Simon},
  journal={Nature Physics},
  volume={10},
  number={10},
  pages={779--784},
  year={2014},
  publisher={Nature Publishing Group UK London},
  doi={10.1038/nphys3061},
}

@article{hofrichter2016direct,
  title={{Direct probing of the Mott crossover in the $\mathrm{SU}(N)$ Fermi-Hubbard model}},
  author={Hofrichter, Christian and Riegger, Luis and Scazza, Francesco and H{\"o}fer, Moritz and Fernandes, Diogo Rio and Bloch, Immanuel and F{\"o}lling, Simon},
  journal={Physical Review X},
  volume={6},
  number={2},
  pages={021030},
  year={2016},
  publisher={APS},
  doi={10.1103/PhysRevX.6.021030},
}

@article{anderson1995observation,
  title={{Observation of Bose-Einstein condensation in a dilute atomic vapor}},
  author={Anderson, Mike H and Ensher, Jason R and Matthews, Michael R and Wieman, Carl E and Cornell, Eric A},
  journal={Science},
  volume={269},
  number={5221},
  pages={198--201},
  year={1995},
  publisher={American Association for the Advancement of Science},
  doi={10.1126/science.269.5221.198},
}

@article{davis1995bose,
  title={{Bose-Einstein condensation in a gas of sodium atoms}},
  author={Davis, Kendall B and Mewes, Marc-Oliver and Andrews, Michael R and Van Druten, Nicolaas J and Durfee, Dallin S and Kurn, David M and Ketterle, Wolfgang},
  journal={Physical Review Letters},
  volume={75},
  number={22},
  pages={3969},
  year={1995},
  publisher={APS},
  doi={10.1103/PhysRevLett.75.3969},
}

@article{matthews1999vortices,
  title={{Vortices in a Bose-Einstein condensate}},
  author={Matthews, Michael R and Anderson, Brian P and Haljan, Peter C and Hall, David S and Wieman, Carl E and Cornell, Eric A},
  journal={Physical Review Letters},
  volume={83},
  number={13},
  pages={2498},
  year={1999},
  publisher={APS},
  doi={10.1103/PhysRevLett.83.2498},
}

@article{aboShaeer2001observation,
  title={{Observation of vortex lattices in Bose-Einstein condensates}},
  author={Abo-Shaeer, Jamil R and Raman, Chandra and Vogels, J M and Ketterle, Wolfgang},
  journal={Science},
  volume={292},
  number={5516},
  pages={476--479},
  year={2001},
  publisher={American Association for the Advancement of Science},
  doi={10.1126/science.1060182},
}

@article{greiner2002quantum,
  title={{Quantum phase transition from a superfluid to a Mott insulator in a gas of ultracold atoms}},
  author={Greiner, Markus and Mandel, Olaf and Esslinger, Tilman and H{\"a}nsch, Theodor W and Bloch, Immanuel},
  journal={Nature},
  volume={415},
  number={6867},
  pages={39--44},
  year={2002},
  publisher={Nature Publishing Group UK London},
  doi={10.1038/415039a},
}

@article{jordens2008mott,
  title={{A Mott insulator of fermionic atoms in an optical lattice}},
  author={J{\"o}rdens, Robert and Strohmaier, Niels and G{\"u}nter, Kenneth and Moritz, Henning and Esslinger, Tilman},
  journal={Nature},
  volume={455},
  number={7210},
  pages={204--207},
  year={2008},
  publisher={Nature Publishing Group UK London},
  doi={10.1038/nature07244},
}

@article{hart2015observation,
  title={{Observation of antiferromagnetic correlations in the Hubbard model with ultracold atoms}},
  author={Hart, Russell A and Duarte, Pedro M and Yang, Tsung-Lin and Liu, Xinxing and Paiva, Thereza and Khatami, Ehsan and Scalettar, Richard T and Trivedi, Nandini and Hazzard, Kaden RA and Hulet, Randall G},
  journal={Nature},
  volume={519},
  number={7542},
  pages={211--214},
  year={2015},
  publisher={Nature Publishing Group UK London},
  doi={10.1038/nature14223},
}

@article{mazurenko2017cold,
  title={{A cold-atom Fermi-Hubbard antiferromagnet}},
  author={Mazurenko, Anton and Chiu, Christie S and Ji, Geoffrey and Parsons, Maxwell F and Kan{\'a}sz-Nagy, M{\'a}rton and Schmidt, Richard and Grusdt, Fabian and Demler, Eugene and Greif, Daniel and Greiner, Markus},
  journal={Nature},
  volume={545},
  number={7655},
  pages={462--466},
  year={2017},
  publisher={Nature Publishing Group UK London},
  doi={10.1038/nature22362},
}

@article{bourgund2025formation,
  title={Formation of individual stripes in a mixed-dimensional cold-atom {Fermi--Hubbard} system},
  author={Bourgund, Dominik and Chalopin, Thomas and Bojovi{\'c}, Petar
          and Schl{\"o}mer, Henning and Wang, Si and Franz, Titus
          and Hirthe, Sarah and Bohrdt, Annabelle and Grusdt, Fabian
          and Bloch, Immanuel and Hilker, Timon A.},
  journal={Nature},
  volume={637},
  pages={57--62},
  year={2025},
  doi={10.1038/s41586-024-08270-7}
}

@article{osheroff1972evidence,
  title={{Evidence for a new phase of solid $^{3}\mathrm{He}$}},
  author={Osheroff, D. D. and Richardson, R. C. and Lee, D. M.},
  journal={Physical Review Letters},
  volume={28},
  number={14},
  pages={885--888},
  year={1972},
  publisher={APS},
  doi={10.1103/PhysRevLett.28.885},
}

@article{leggett1975theoretical,
  title={{A theoretical description of the new phases of liquid $^{3}\mathrm{He}$}},
  author={Leggett, Anthony J.},
  journal={Reviews of Modern Physics},
  volume={47},
  number={2},
  pages={331--414},
  year={1975},
  publisher={APS},
  doi={10.1103/RevModPhys.47.331},
}

@article{xu2025neutral,
  title={{A neutral-atom Hubbard quantum simulator in the cryogenic regime}},
  author={Xu, Muqing and Kendrick, Lev Haldar and Kale, Anant and Gang, Youqi and Feng, Chunhan and Zhang, Shiwei and Young, Aaron W. and Lebrat, Martin and Greiner, Markus},
  journal={Nature},
  volume={642},
  number={8069},
  pages={909--915},
  year={2025},
  doi={10.1038/s41586-025-09112-w}
}

@article{kendrick2026pseudogap,
  title={{Pseudogap in a Fermi-Hubbard quantum simulator}},
  author={Kendrick, Lev Haldar and Kale, Anant and Gang, Youqi and Deters, Alexander Dennisovich and Lebrat, Martin and Young, Aaron W. and Greiner, Markus},
  journal={Nature},
  volume={656},
  number={8128},
  pages={602--608},
  year={2026},
  doi={10.1038/s41586-026-10875-z}
}

@article{zhang2015orbital,
  title={{Orbital Feshbach Resonance in Alkali-Earth Atoms}},
  author={Zhang, Ren and Cheng, Yanting and Zhai, Hui and Zhang, Peng},
  journal={Physical Review Letters},
  volume={115},
  number={13},
  pages={135301},
  year={2015},
  publisher={APS},
  doi={10.1103/PhysRevLett.115.135301},
}

@article{page2011rapid,
  title={{Rapid Cooling of the Neutron Star in Cassiopeia A Triggered by Neutron Superfluidity in Dense Matter}},
  author={Page, Dany and Prakash, Madappa and Lattimer, James M. and Steiner, Andrew W.},
  journal={Physical Review Letters},
  volume={106},
  number={8},
  pages={081101},
  year={2011},
  publisher={APS},
  doi={10.1103/PhysRevLett.106.081101},
}

@article{kumamoto2024kohn,
  title={{Kohn-Luttinger effect in dense matter and its implications for neutron stars}},
  author={Kumamoto, Mia and Reddy, Sanjay},
  journal={Physical Review C},
  volume={110},
  number={2},
  pages={025804},
  year={2024},
  publisher={APS},
  doi={10.1103/PhysRevC.110.025804},
}

@article{trebst2006dwave,
  title={{$d$-Wave Resonating Valence Bond States of Fermionic Atoms in Optical Lattices}},
  author={Trebst, Simon and Schollw{\"o}ck, Ulrich and Troyer, Matthias and Zoller, Peter},
  journal={Physical Review Letters},
  volume={96},
  pages={250402},
  year={2006},
  publisher={APS},
  doi={10.1103/PhysRevLett.96.250402},
}

@article{kagan2015anomalous,
  title={{Anomalous superconductivity and superfluidity in repulsive fermion systems}},
  author={Kagan, M. Yu. and Mitskan, V. A. and Korovushkin, M. M.},
  journal={Physics-Uspekhi},
  volume={58},
  pages={733--761},
  year={2015},
  doi={10.3367/UFNe.0185.201508a.0785},
}

@article{rosch2008metastable,
  title={{Metastable Superfluidity of Repulsive Fermionic Atoms in Optical Lattices}},
  author={Rosch, A. and Rasch, D. and Binz, B. and Vojta, M.},
  journal={Physical Review Letters},
  volume={101},
  pages={265301},
  year={2008},
  publisher={APS},
  doi={10.1103/PhysRevLett.101.265301},
}

@article{paiva2010fermions,
  title={{Fermions in 2D Optical Lattices: Temperature and Entropy Scales for Observing Antiferromagnetism and Superfluidity}},
  author={Paiva, T. and Scalettar, R. T. and Randeria, M. and Trivedi, N.},
  journal={Physical Review Letters},
  volume={104},
  pages={066406},
  year={2010},
  publisher={APS},
  doi={10.1103/PhysRevLett.104.066406},
}

@article{andersen2007magnetic,
  title={{Magnetic and superfluid phases of confined fermions in two-dimensional optical lattices}},
  author={Andersen, M. L. and Bruun, G. M.},
  journal={Physical Review A},
  volume={76},
  pages={041602},
  year={2007},
  publisher={APS},
  doi={10.1103/PhysRevA.76.041602},
}

@article{isaev2019topological,
  title={{Topological superfluidity with repulsive alkaline-earth atoms in optical lattices}},
  author={Isaev, L. and Kaufman, A. and Ortiz, G. and Rey, A. M.},
  journal={New Journal of Physics},
  volume={21},
  pages={073049},
  year={2019},
  doi={10.1088/1367-2630/ab2ee0},
}

@article{keles2024pairing,
  title={{Pairing from repulsion in a two-dimensional Fermi gas with soft-core interactions}},
  author={Keles, Ahmet and Li, Xiaopeng and Zhao, Erhai},
  journal={Physical Review B},
  volume={109},
  pages={054519},
  year={2024},
  publisher={APS},
  doi={10.1103/PhysRevB.109.054519},
}

@article{inaba2012superfluid,
  title={{Superfluid State of Repulsively Interacting Three-Component Fermionic Atoms in Optical Lattices}},
  author={Inaba, Kensuke and Suga, Sei-ichiro},
  journal={Physical Review Letters},
  volume={108},
  pages={255301},
  year={2012},
  publisher={APS},
  doi={10.1103/PhysRevLett.108.255301},
}

@article{lake2016rashba,
  title={{Rashba versus Kohn-Luttinger: Evolution of $p$-wave superconductivity in magnetized two-dimensional Fermi gases subject to spin-orbit interactions}},
  author={Lake, Ethan and Webb, Caleb and Pesin, D. A. and Starykh, O. A.},
  journal={Physical Review B},
  volume={93},
  pages={214516},
  year={2016},
  publisher={APS},
  doi={10.1103/PhysRevB.93.214516},
}

@phdthesis{Goosen2011,
  author = {Goosen, Maikel Robert},
  title  = {Universal Relations between Feshbach Resonances and Molecules},
  school = {Technische Universiteit Eindhoven},
  year   = {2011},
  doi    = {10.6100/IR715622},
  url    = {https://pure.tue.nl/ws/files/3574294/715622.pdf},
  note   = {See Table 6.1, p. 98}
}

@phdthesis{Ludewig2012,
  author = {Ludewig, Antje},
  title  = {Feshbach Resonances in {$^{40}$K}},
  school = {University of Amsterdam},
  year   = {2012},
  url    = {https://staff.fnwi.uva.nl/j.t.m.walraven/walraven/theses_files/AntjeLudewig2012.pdf},
  note   = {See Table 4.1, p. 67, and Table 5.1, p. 72}
}

@phdthesis{RegalThesis2005,
  author        = {Regal, Cindy},
  title         = {Experimental Realization of {BCS--BEC} Crossover Physics with a Fermi Gas of Atoms},
  school        = {University of Colorado at Boulder},
  year          = {2005},
  eprint        = {cond-mat/0601054},
  archivePrefix = {arXiv},
  url           = {https://arxiv.org/abs/cond-mat/0601054},
  note          = {See Table 5.1, p. 52}
}

@phdthesis{Krauser2014,
  author = {Krauser, Jasper},
  title = {Coherent Spin Dynamics in Fermionic Quantum Gases: From Two-Body to Many-Body Physics},
  school = {Universit{\"a}t Hamburg},
  year = {2014},
  url = {https://www2.physnet.uni-hamburg.de/services/biblio/dissertation/dissfbPhysik/___Volltexte/Jasper___Krauser/Jasper___Krauser.pdf}
}

@article{Krauser2017,
  title={Investigation of {Feshbach} resonances in ultracold {$^{40}$K} spin mixtures},
  author={Krauser, J. S. and Heinze, J. and G{\"o}tze, S. and Langbecker, M.
          and Fl{\"a}schner, N. and Cook, L. and Hanna, T. M.
          and Tiesinga, E. and Sengstock, K. and Becker, C.},
  journal={Physical Review A},
  volume={95},
  number={4},
  pages={042701},
  year={2017},
  publisher={APS},
  doi={10.1103/PhysRevA.95.042701}
}

@article{Shkedrov2018,
  author  = {Shkedrov, Constantine and Florshaim, Yanay and
             Ness, Gal and Gandman, Andrey and Sagi, Yoav},
  title   = {High-Sensitivity rf Spectroscopy of a Strongly
             Interacting {Fermi} Gas},
  journal = {Physical Review Letters},
  volume  = {121},
  number  = {9},
  pages   = {093402},
  year    = {2018},
  doi     = {10.1103/PhysRevLett.121.093402},
  url     = {https://doi.org/10.1103/PhysRevLett.121.093402}
}

@article{Smale2019,
  author  = {Smale, Scott and He, Peiru and Olsen, Ben A. and
             Jackson, Kenneth G. and Sharum, Haille and
             Trotzky, Stefan and Marino, Jamir and
             Rey, Ana Maria and Thywissen, Joseph H.},
  title   = {Observation of a transition between dynamical phases
             in a quantum degenerate {Fermi} gas},
  journal = {Science Advances},
  volume  = {5},
  number  = {8},
  pages   = {eaax1568},
  year    = {2019},
  doi     = {10.1126/sciadv.aax1568},
  url     = {https://doi.org/10.1126/sciadv.aax1568}
}

@article{HirschFye1986,
  author  = {Hirsch, J. E. and Fye, R. M.},
  title   = {Monte Carlo method for magnetic impurities in metals},
  journal = {Physical Review Letters},
  volume  = {56},
  number  = {23},
  pages   = {2521--2524},
  year    = {1986},
  doi     = {10.1103/PhysRevLett.56.2521},
  url     = {https://doi.org/10.1103/PhysRevLett.56.2521}
}

@article{Regal2003,
  author  = {Regal, C. A. and Jin, D. S.},
  title   = {Measurement of Positive and Negative Scattering
             Lengths in a {Fermi} Gas of Atoms},
  journal = {Physical Review Letters},
  volume  = {90},
  number  = {23},
  pages   = {230404},
  year    = {2003},
  doi     = {10.1103/PhysRevLett.90.230404},
  url     = {https://doi.org/10.1103/PhysRevLett.90.230404}
}

@article{sewer2002quantum,
  title={{Quantum Monte Carlo study of the three-dimensional attractive Hubbard model}},
  author={Sewer, Alain and Zotos, Xenophon and Beck, Hans},
  journal={Physical Review B},
  volume={66},
  pages={140504},
  year={2002},
  publisher={APS},
  doi={10.1103/PhysRevB.66.140504},
}

@article{shao2024antiferromagnetic,
  title={{Antiferromagnetic phase transition in a 3D fermionic Hubbard model}},
  author={Shao, Hou-Ji and Wang, Yu-Xuan and Zhu, De-Zhi and Zhu, Yan-Song and Sun, Hao-Nan and Chen, Si-Yuan and Zhang, Chi and Fan, Zhi-Jie and Deng, Youjin and Yao, Xing-Can and Chen, Yu-Ao and Pan, Jian-Wei},
  journal={Nature},
  volume={632},
  number={8024},
  pages={267--272},
  year={2024},
  publisher={Nature Publishing Group UK London},
  doi={10.1038/s41586-024-07689-2},
}

@misc{chen2026extreme,
  title={{Extreme competition between stripes and superconductivity in the hole-doped Hubbard model}},
  author={Chen, Ao and Chi, Runze and Gray, Johnnie and Du, Si-Jing and Chan, Garnet Kin-Lic},
  year={2026},
  eprint={2610.30321},
  archivePrefix={arXiv},
  primaryClass={cond-mat.str-el},
  url={https://arxiv.org/abs/2610.30321},
}

@article{liu2025interplay,
  title={{Interplay between the pseudogap and superconductivity in doped Mott insulators: a cluster dynamical mean-field theory study}},
  author={Liu, Jinbin and Yao, Dao-Xin and Wu, Wei},
  journal={Chinese Physics Letters},
  volume={42},
  number={8},
  pages={080711},
  year={2025},
  publisher={IOP Publishing},
  doi={10.1088/0256-307X/42/8/080711},
}

@article{emery1995importance,
  title={{Importance of phase fluctuations in superconductors with small superfluid density}},
  author={Emery, V. J. and Kivelson, S. A.},
  journal={Nature},
  volume={374},
  number={6521},
  pages={434--437},
  year={1995},
  publisher={Nature Publishing Group UK London},
  doi={10.1038/374434a0},
}

\clearpage
\appendix
\setcounter{secnumdepth}{1}

\section{Method}
We use determinant quantum Monte Carlo
(DQMC)~\cite{blankenbecler1981monte} and dynamical mean-field theory
(DMFT)~\cite{georges1996dynamical} to investigate the effective pairing
interaction and the superfluid transition. In DQMC, we calculate the
uniform on-site $s$-wave pairing susceptibility $\chi$ of the target
flavors $(1,\cN)$ and its bubble contribution $\chi_0$. We define the
effective pairing response as
\begin{equation}
    \chi_{\mathrm{eff}}(U') = \chi(U') - \chi_0(U').
\end{equation}

Here, $U'$ denotes the direct on-site repulsion between the pairing $(1,\cN)$ flavors.
The full pairing susceptibility is
$\chi = \int_0^\beta d\tau\,
\langle\hat{\Delta}(\tau)\hat{\Delta}^{\dagger}(0)\rangle$,
where $\hat{\Delta}^{\dagger} = N_s^{-1/2}\sum_i
\hat{c}_{i,1}^{\dagger}\hat{c}_{i,\cN}^{\dagger}$ is the pair creation
operator, $N_s$ is the number of lattice sites, and $\beta = 1/T$ is
the inverse temperature. The bubble contribution is
$\chi_0 = N_s^{-1}\sum_{i,j}\int_0^\beta d\tau\,
G_{ij}^{1}(\tau)G_{ij}^{\cN}(\tau)$, where
$G_{ij}^{\sigma}(\tau) = -\langle T_\tau
\hat{c}_{i,\sigma}(\tau)\hat{c}_{j,\sigma}^{\dagger}(0)\rangle$
is the single-particle Green function. A positive (negative)
$\chi_{\mathrm{eff}}$ indicates that vertex corrections enhance
(suppress) the pairing response relative to the bubble.

To quantify the effective pairing interaction, we apply and increase the pair-breaking $U'$,  while
locating the zero crossing at $U'_c$,
\begin{equation}
    \chi_{\mathrm{eff}}(U'_c) = 0, \qquad V^* = -U'_c.
\end{equation}

Thus, $|V^*|$ measures the effective attraction that compensates a pair-breaking  direct repulsion $U'$, which can bring the full
pairing susceptibility to its bubble value, as shown in Figure.~\ref{fig:chi_eff_crossing} in the Appendix. 
Unless otherwise stated, the DQMC values of $V^*$ reported
in the main text were obtained on a $4\times4\times4$ cubic lattice at
$\beta =0.5$, using $N_\tau=64$ imaginary-time slices.

We further use DMFT to study the superfluid transition. The lattice model
is mapped onto an effective impurity problem coupled to a self-consistent bath,
which is solved using the Hirsch--Fye determinant quantum Monte Carlo method~\cite{HirschFye1986}.
The effective medium is updated using the lattice Green function, and the
procedure is repeated until self-consistency is reached. The imaginary-time interval $[0,\beta]$ is
divided into $N_\tau$ slices, giving a imaginary time step $\Delta\tau=\beta/N_\tau$. The convergence of our results with
respect to $\Delta\tau \rightarrow 0$ is examined by comparing the self-energy at
different discretizations, as shown in Appendix~\ref{app:time-step}.


\section{Effective attraction in $\mathrm{SU}^{\dagger}(3)$ model }
\label{app:sud3 theory}

Here we offer an alternative derivation of the emergent pairing attraction in the $\mathrm{SU}^{\dagger}(3)$ model. We consider the $\mathrm{SU}^{\dagger}(3)$ model with the interactions
of \textit{model A}. Flavors 1 and 3 form the target pairing channel, and flavor
2 is the mediator. The bare on-site couplings are $U_{13}=0$ and
$U_{12}=U_{23}=U>0$. On a lattice with an even number of sites $N_s$,
we work at half filling with fixed populations
$N_1=N_2=N_3=N_s/2$. We start from the atomic limit $t=0$.
With the half-filling chemical potentials $\mu_1=\mu_3=U/2$
and $\mu_2=U$, the on-site Hamiltonian, including the
chemical-potential terms, is
\begin{equation}
\begin{aligned}
\hat H_{\mathrm{int}}
={}&U\sum_i\hat n_{i,2}(\hat n_{i,1}+\hat n_{i,3})\\
&-\frac{U}{2}(\hat N_1+\hat N_3)-U\hat N_2 ,
\end{aligned}
\label{eq:app_su3_atomic_hamiltonian}
\end{equation}
where $\hat N_\sigma=\sum_i\hat n_{i,\sigma}$.

At strong coupling, we first restrict the counting to configurations
without triple occupancy, so that
$\hat n_{i,1}\hat n_{i,2}\hat n_{i,3}=0$ on every site.
We define $\hat P=\sum_i\hat n_{i,1}\hat n_{i,3}$ to count sites
with a  pair. Among sites with exactly one pairing particle,
$\hat O=\sum_i(\hat n_{i,1}+\hat n_{i,3})\hat n_{i,2}$ counts those
with a mediator, and $\hat S=\sum_i
(\hat n_{i,1}+\hat n_{i,3}-2\hat n_{i,1}\hat n_{i,3})
(1-\hat n_{i,2})$ counts those without one.
Each pairing particle belongs to a pair or to one of the two singly
occupied classes. Thus $\hat N_1+\hat N_3=2\hat P+\hat O+\hat S$
in the restricted subspace, and
\begin{equation}
\hat H_{\mathrm{int}}
=-U\hat P+\frac{U}{2}(\hat O-\hat S)-U\hat N_2 .
\label{eq:app_su3_interaction_counts}
\end{equation}

For a fixed occupation pattern of spin flavors 1 and 3, we minimize
the energy over the arrangements of flavor 2. At fixed populations,
the chemical-potential terms are constant, so this is equivalent to
minimizing $O$. Let $F$ count sites with neither pairing flavor,
irrespective of their mediator occupancy. Counting the pairing
particles gives $2P+O+S=N_s$, while counting the lattice sites
gives $P+O+S+F=N_s$. Hence $F=P$. Placing a mediator on a site
with no pairing particle costs no repulsion, whereas placing one on a
site with exactly one pairing particle costs $U$. A pair site cannot
accommodate a mediator under the no-triple-occupancy constraint.
We therefore fill all $F$ zero-cost sites and place the remaining
$N_s/2-P$ mediators on distinct sites among the $N_s-2P$ sites
with exactly one pairing particle. This arrangement is possible for
all $0\le P\le N_s/2$ and gives
\begin{equation}
\begin{aligned}
O_{\min} &= N_s/2-P,\\
S_{\min} &= N_s-2P-O_{\min}=N_s/2-P .
\end{aligned}
\label{eq:app_su3_min_counts}
\end{equation}
Here $S_{\min}$ is the value of $S$ in the configurations that
minimize $O$, rather than a separate minimum of $S$.

The term $(U/2)(O-S)$ therefore cancels in the energy-minimizing
mediator configurations, yielding $E_{\min}(P)=-UP-UN_s/2$.
Dropping the constant at fixed populations gives the static
effective interaction
\begin{equation}
\hat H_{\mathrm{int}}^{\mathrm{eff}}
=-U\sum_i\hat n_{i,1}\hat n_{i,3}.
\label{eq:app_su3_static_effective_interaction}
\end{equation}
Each additional on-site pair lowers the minimized static
energy by $U$. If mediator dynamics is neglected and nearest-neighbor
hopping is restored only for flavors 1 and 3, the pairing sector can
be approximated by an attractive Hubbard model,
\begin{equation}
\begin{aligned}
\hat H_{\mathrm{eff}}
\simeq{}&
-t\sum_{\langle i,j\rangle}\sum_{\sigma\in\{1,3\}}
(\hat c_{i,\sigma}^{\dagger}\hat c_{j,\sigma}+\mathrm{H.c.})\\
&-U\sum_i\hat n_{i,1}\hat n_{i,3}
-\sum_i\sum_{\sigma\in\{1,3\}}
\tilde\mu_\sigma\hat n_{i,\sigma}.
\end{aligned}
\label{eq:app_su3_effective_hubbard}
\end{equation}
The chemical potentials $\tilde{\mu}_\sigma$ are chosen so that the
populations of the pairing flavors match in the original and effective
models. Equation~(A5) is an attractive Hubbard approximation that retains
the hopping of the pairing flavors while neglecting mediator dynamics.
In the atomic limit at half-filling, each additional on-site pairing
pair lowers the minimized energy by $U$. This atomic-limit result is
consistent with the approximately linear increase of $|V^*|$ with $U$
observed in the strong-coupling regime in our DQMC data.

\begin{figure}[H]
    \centering
    \includegraphics[width=0.8\columnwidth]{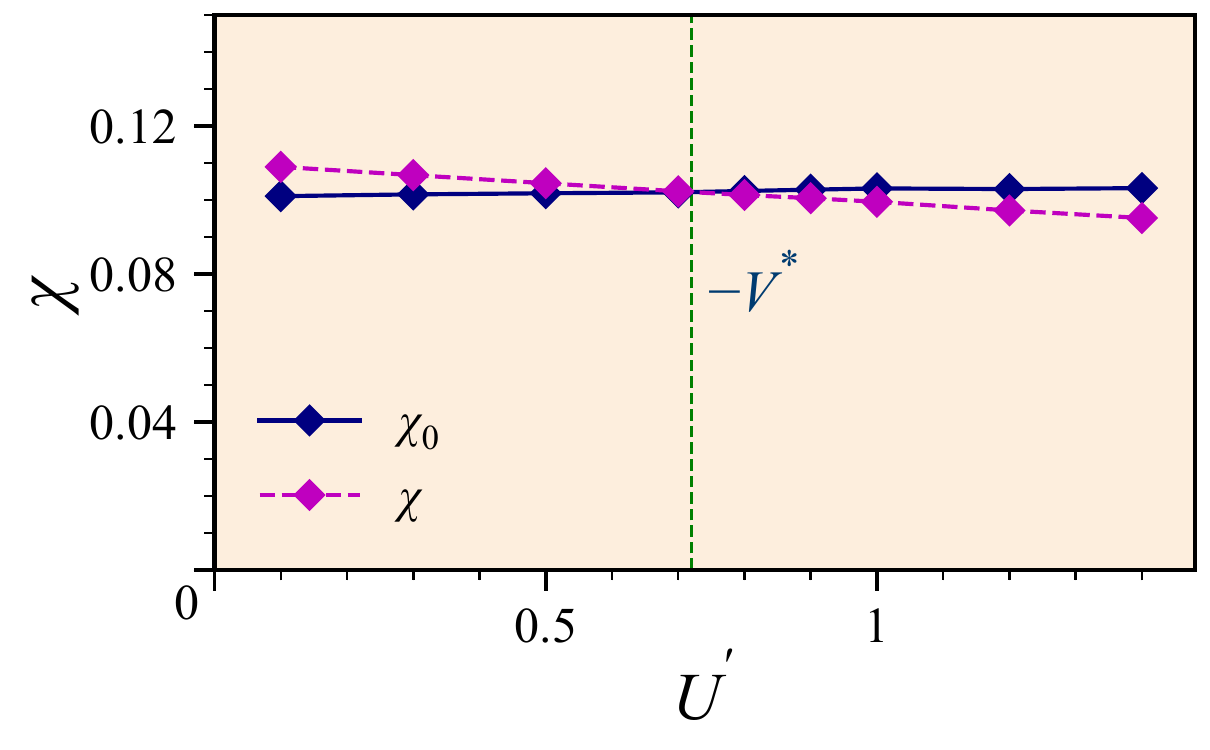}
    \caption{Pairing susceptibility $\chi$ and its bubble contribution $\chi_0$ for the $(1,6)$ channel
      of the $\mathrm{SU}^{\dagger}(6)$ (Model A) as functions of the direct on-site repulsion
      $U'$. All other interflavor interactions are fixed at $U=3$, and $\beta=0.5$. The
      green dashed line marks the crossing at $U'_c=-V^*$.}
    \label{fig:chi_eff_crossing}
\end{figure}

\section{Trotter Error Convergence}
\label{app:time-step}

\begin{figure}[t]
    \centering
    \includegraphics[width=0.7\columnwidth]{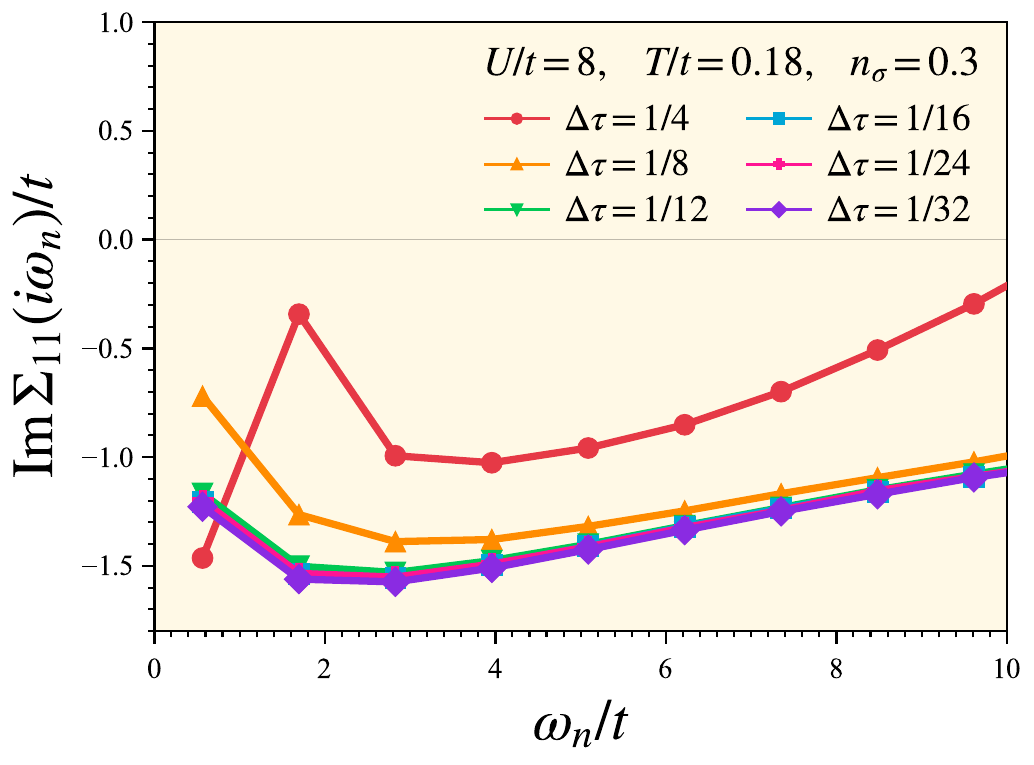}
    \caption{Imaginary part of the self-energy, $\mathrm{Im}\,\Sigma_{11}(i\omega_n)/t$, as a function of
      Matsubara frequency for different imaginary-time steps $\Delta \tau$ in Hirsch-Fye solver at $U/t=8$, $T/t=0.18$, and $n_\sigma=0.3$.
     }
    \label{fig:trotter_convergence}
\end{figure}

To assess the Trotter error in Hirsch-Fye solver in DMFT calculations, we
compare the imaginary part of the self-energy obtained with different time steps $\Delta \tau$.
Fig.~\ref{fig:trotter_convergence} shows $\mathrm{Im}\,\Sigma_{11}(i\omega_n)$ for different $\Delta \tau$ at $U/t=8$, $T/t=0.18$, and
$n_\sigma=0.3$. Here we can see that the results converge nicely for $\Delta \tau \leq 1/16$. Thus our choice of   $\Delta \tau \leq 1/32$
 ensures the negligible Trotter error in DMFT calculations.

\section{Scattering and lattice depth  in $^{173}$Yb }
\label{app:ofr_comparison}

To obtain Eq.~\ref{eq:OFR_as}, we used scattering lengths
extracted from the inset of Fig.~2 of Ref.~\cite{hofer2015observation}.
In that work, data for different nuclear-spin combinations were
compared by rescaling the magnetic field as
$B\rightarrow(\Delta m_F/5)B$. The rescaled data were reported
to collapse onto a single curve without further adjustment.
This observation motivates the reveal of the dependence of scattering length $a_s$ on $\Delta m_F B$
adopted in Eq.~\eqref{eq:OFR_as}.
For $\Delta m_F=5$, Eq.~\eqref{eq:OFR_as} reduces to
\begin{equation}
    a_s(B,5)=219.5a_0\left(
    1-\frac{362\,\mathrm{G}}{B-55\,\mathrm{G}}
    \right).
    \label{eq:ofr_dm5_comparison}
\end{equation}
$55\,\mathrm{G}$ here is the central
value of the resonance field reported in
Ref.~\cite{hofer2015observation}, while $417\,\mathrm{G}$ is the reported zero-crossing field.  Thus the $362\,\mathrm{G}$ is
the difference between the two characteristic fields. The prefactor $219.5a_0$ is adopted as an
approximate scattering-length scale from the orbital-singlet
scattering length quoted in the same reference. No additional
parameters are used to  fit the extracted points.

\begin{figure}[t]
    \centering
    \includegraphics[width=\columnwidth]{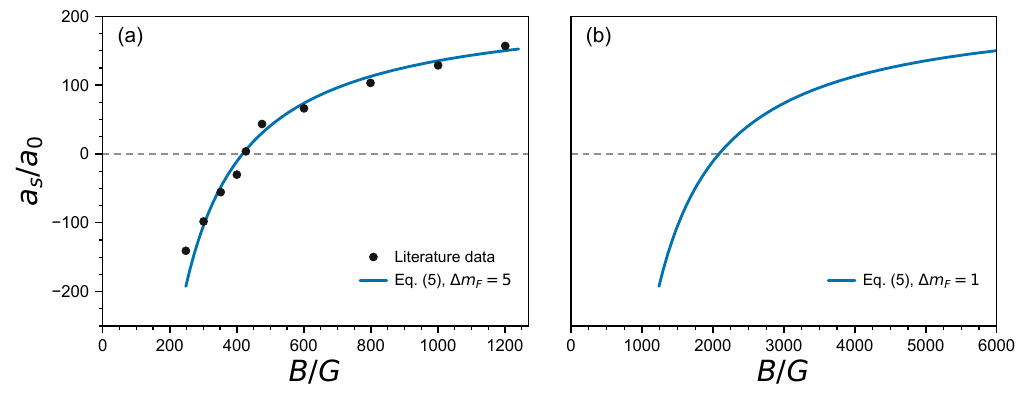}
    \caption{Scattering length $a_s$ as a function of magnetic field $B$. (a)
      $\Delta m_F=5$. Black circles are data digitized from the inset of
      Fig.~2 of Ref.~\cite{hofer2015observation}. (b) $\Delta m_F=1$. Only the calculated
      curve is shown. The solid curves in both panels are obtained from
      Eq.~\ref{eq:OFR_as} without additional fitting.}
    \label{fig:ofr_comparison}
\end{figure}

As shown in Fig.~\ref{fig:ofr_comparison}, this parametrization reproduces well the overall off-resonant
magnetic-field dependence of the extracted data.  Note that our study
primarily concerns the zero-crossing regime, which is far away from the resonance pole. This comparison
shows that Eq.~\eqref{eq:OFR_as} provides a reasonable approximate description of the scattering
lengths  of $^{173}$Yb atoms in the considered field range.


In the proposed three-dimensional cubic lattice, the magnetic field
is held near $B \approx 2085\,\mathrm{G}$, the estimated  zero
crossing for the scattering-length of the pairing channels. The ratio $U/t$ then can be varied by
changing the lattice depth at this $B$. To estimate the required depths, we consider an isotropic cubic optical
lattice with a wavelength of approximately $759\,\mathrm{nm}$.
We extract $t$ from the lowest Bloch band and estimate $U$ using the
corresponding Wannier functions and the ground-state scattering length
$a_{gg}=199.50a_0$. Within this approximation, $U/t=4$--$12$
corresponds to lattice depths of approximately $4.7$--$7.3\,E_R$
per axis, where $E_R=h^2/(2m\lambda^2)$ is the recoil energy.
Estimates for selected values of $U/t$ are listed in
Table~\ref{tab:estimated_cubic_lattice_depths}.

For comparison, Fig.~1(b) of Ref.~\cite{hofrichter2016direct} reports
$U/t^\ast=0.38$ and $1.3$ at lattice depths of $5E_R$ and $8E_R$,
respectively, for ground-state $^{173}\mathrm{Yb}$ in a
three-dimensional cubic lattice. Using their convention $t^\ast=12t$,
these values correspond to $U/t\simeq 4.6$ and $15.6$.
This comparison supports the scale of the estimated depths,  the
tabulated values are, however,  intended only as a guide for choosing experimental
parameters. They are not a direct calibration of the proposed
ground--clock mixture at $2085\,\mathrm{G}$.

\begin{table}[t]
    \centering
    \caption{Estimated lattice depths for selected $U/t$
    values in an isotropic three-dimensional cubic lattice.}
    \label{tab:estimated_cubic_lattice_depths}
    \begin{tabular*}{0.60\columnwidth}{@{\extracolsep{\fill}}cc@{}}
        \hline\hline
        $U/t$ & Depth per axis $V_0/E_R$ \\
        \hline
         4 & 4.7 \\
         6 & 5.6 \\
         8 & 6.3 \\
        10 & 6.8 \\
        12 & 7.3 \\
        \hline\hline
    \end{tabular*}
\end{table}

\section{Cubic-lattice density-wave state}
\label{app:cubic_dw_densities}

Table~\ref{tab:cubic_dw_densities} lists the flavor-resolved
densities for a representative density-wave state in the
cubic-lattice phase diagram of Fig.~\ref{fig:phase}. Flavors $1$ and $6$ have
higher densities on sublattice~B, whereas flavors $2-4$ have higher densities on sublattice~A.

\begin{table}[H]
    \centering
    \caption{Sublattice densities of the cubic-lattice
    $\mathrm{SU}^{\dagger}(6)$ density-wave state for model~B
    at $U/t=8$, target filling $n_\sigma=0.4$, and $T/t=0.5$.}
    \label{tab:cubic_dw_densities}
    \begin{tabular*}{0.80\columnwidth}{@{\extracolsep{\fill}}ccc@{}}
        \hline\hline
        Flavor $\sigma$ & $n_\sigma^A$ & $n_\sigma^B$ \\
        \hline
        1 & 0.227 & 0.578 \\
        2 & 0.508 & 0.287 \\
        3 & 0.501 & 0.296 \\
        4 & 0.475 & 0.320 \\
        5 & 0.392 & 0.415 \\
        6 & 0.225 & 0.580 \\
        \hline\hline
    \end{tabular*}
\end{table}

\section{Alternative route with $^{40}\mathrm{K}$}
\label{app:40K}

We now propose a possible alternative experimental route, the magnetic Feshbach resonances of $^{40}\mathrm{K}$,
to be used to control the required symmetry broken Hubbard interactions. Unlike the $^{173}\mathrm{Yb}$ system,
$^{40}\mathrm{K}$ does not have an intrinsically SU(6)-symmetric
scattering background, and its interactions generally differ across
collision channels.

Within the lowest hyperfine manifold $f=9/2$, we consider  four
states $m_f=\{+1/2,-1/2,-3/2,-5/2\}$ for a possible $\cN=4$ realization. We choose $(+1/2,-1/2)$
as the target pairing channel and use the other two states as
mediators. The target channel has a broad resonance near
$390\,\mathrm{G}$ and a measured scattering-length zero crossing
at $416.1(0.1)\,\mathrm{G}$, with an additional estimated field
calibration uncertainty of $0.2\,\mathrm{G}$~\cite{Krauser2017}.
The direct interaction in this channel can thus be tuned close to
zero near this field.

Table~\ref{tab:40K_experiment} summarizes the available $s$-wave
resonance data. Within the chosen set, resonance data are also
available for $(-3/2,-5/2)$ and $(-3/2,-1/2)$. The local
background scattering lengths for these two channels range from
approximately $140a_0$ to $210a_0$\cite{Ludewig2012,Goosen2011}.
For $(-3/2,-1/2)$, the broad resonance at $292.7\,\mathrm{G}$
gives a calculated zero crossing near
$320.2\,\mathrm{G}$~\cite{Ludewig2012,Goosen2011}.
The table retains data involving $-7/2$ or $-9/2$ for reference;
neither state belongs to the proposed mixture.

We found no channel-specific $s$-wave resonance positions or
scattering-length zero crossings for $(+1/2,-3/2)$,
$(+1/2,-5/2)$, or $(-1/2,-5/2)$ in the available sources.
To assess whether the mixture can approximate the
$\mathrm{SU}^{\dagger}(4)$ interaction structure, the scattering
lengths of all five non-target channels need to be established
near $416.1\,\mathrm{G}$ to determine whether they are positive
and comparable in magnitude. Inelastic collisions and atom loss
also need to be assessed.

\begin{table}[H]
    \centering
    \caption{Selected $s$-wave Feshbach-resonance data for
    $^{40}\mathrm{K}$.}
    \label{tab:40K_experiment}
    \scriptsize
    \setlength{\tabcolsep}{2.1pt}
    \renewcommand{\arraystretch}{1.23}
    \begin{tabular*}{0.98\columnwidth}{@{\extracolsep{\fill}}cccccc@{}}
    \hline\hline
    $(m_1,m_2)$ & $B_{\rm res}$ & $\Delta B$ & $B_{\rm zero}$ & Type & Ref. \\
    \hline
    \multirow{17}{*}{$(+1/2,-1/2)$} & 17.3 & 0.06 & -- & T & \cite{Krauser2017} \\
     & 30.9 & 0.2 & -- & T & \cite{Krauser2017,Krauser2014} \\
     & 53.4 & 0.4 & -- & T & \cite{Krauser2017,Krauser2014} \\
     & 87.1 & 0.4 & -- & T & \cite{Krauser2017,Krauser2014} \\
     & 93.6 & -- & -- & T & \cite{Krauser2017} \\
     & 109.9 & 0.02 & -- & T & \cite{Krauser2017} \\
     & 145.1 & 0.03 & -- & T & \cite{Krauser2017} \\
     & 246.6 & 2.0 & -- & T & \cite{Krauser2017,Krauser2014} \\
     & 389.7 & 26.7 & $416.1(0.1)^{\mathrm{M}}$ & T & \cite{Krauser2017} \\
     & 389.5(0.1) & 25.9(0.8) & -- & S & \cite{Krauser2014} \\
     & 17.3 & 0.1 & -- & T & \cite{Krauser2014} \\
     & 389.6 & 26.4 & -- & T & \cite{Krauser2014} \\
     & 15.3(3.8) & $3.8^{\mathrm{L}}$ & -- & L & \cite{Krauser2014} \\
     & 30.5(3.8) & $3.8^{\mathrm{L}}$ & -- & L & \cite{Krauser2014} \\
     & 53.4(3.8) & $3.8^{\mathrm{L}}$ & -- & L & \cite{Krauser2014} \\
     & 87.5(3.8) & $3.8^{\mathrm{L}}$ & -- & L & \cite{Krauser2014} \\
     & 245.6(0.8) & $2.5^{\mathrm{L}}$ & -- & L & \cite{Krauser2014} \\
    \hline\hline
    \end{tabular*}
\end{table}

\begin{table}[t]
    \centering
    {\small \tablename~\ref{tab:40K_experiment}. (Continued.)\par}
    \vspace{3pt}
    \scriptsize
    \setlength{\tabcolsep}{2.1pt}
    \renewcommand{\arraystretch}{1.23}
    \begin{tabular*}{0.98\columnwidth}{@{\extracolsep{\fill}}cccccc@{}}
    \hline\hline
    $(m_1,m_2)$ & $B_{\rm res}$ & $\Delta B$ & $B_{\rm zero}$ & Type & Ref. \\
    \hline
    \multirow{5}{*}{$(-9/2,-7/2)$} & 202.14(0.01) & 6.70(0.03) & $209.068(0.010)^{\mathrm{M}}$ & S & \cite{Shkedrov2018,Smale2019} \\
     & 202.10(7) & 7.8(6) & -- & S & \cite{RegalThesis2005} \\
     & 202.10(7) & 7.0(2) & -- & S & \cite{Ludewig2012} \\
     & 202.10(7) & 7.5(1) & -- & S & \cite{Ludewig2012} \\
     & 202.1 & 6.9 & -- & T & \cite{Ludewig2012} \\
    \hline
    \multirow{3}{*}{$(-9/2,-5/2)$} & 224.21(5) & 9.7(6) & -- & S & \cite{RegalThesis2005,Ludewig2012,Regal2003} \\
     & 224.21(5) & 7.6(1) & -- & S & \cite{Ludewig2012} \\
     & 224.2 & 7.2 & -- & T & \cite{Ludewig2012} \\
    \hline
    \multirow{4}{*}{$(-7/2,-5/2)$} & $\sim174$ & $\sim7$ & -- & S & \cite{RegalThesis2005} \\
     & 174.3 & 7.9 & -- & T & \cite{Ludewig2012} \\
     & 228.7 & 8.2 & -- & T & \cite{Ludewig2012} \\
     & 228.8(4) & $2.4(3)^{\mathrm{L}}$ & -- & L & \cite{Ludewig2012} \\
    \hline
    \multirow{4}{*}{$(-7/2,-3/2)$} & 169.1 & 1.0 & -- & T & \cite{Ludewig2012} \\
     & 260.5 & 11.2 & -- & T & \cite{Ludewig2012} \\
     & 168.5(4) & -- & -- & L & \cite{Ludewig2012} \\
     & 260.3(6) & -- & -- & L & \cite{Ludewig2012} \\
    \hline
    \multirow{8}{*}{$(-5/2,-3/2)$} & 22.44 & 0.065 & -- & T & \cite{Ludewig2012} \\
     & 178.3 & 8.7 & -- & T & \cite{Ludewig2012} \\
     & 255.1 & 15.7 & -- & T & \cite{Ludewig2012} \\
     & 177.774 & 9.056 & $186.83^{\mathrm{F}}$ & F & \cite{Ludewig2012} \\
     & 178.3 & 8.7 & $187.00^{\mathrm{C}}$ & H & \cite{Ludewig2012} \\
     & 22.1(3) & $0.7(2)^{\mathrm{L}}$ & -- & L & \cite{Ludewig2012} \\
     & 178(1) & $6(1)^{\mathrm{L}}$ & -- & L & \cite{Ludewig2012} \\
     & 254.8(9) & $5(1)^{\mathrm{L}}$ & -- & L & \cite{Ludewig2012} \\
    \hline
    \multirow{10}{*}{$(-3/2,-1/2)$} & 38.07 & 0.37 & -- & T & \cite{Ludewig2012} \\
     & 102.24 & 0.0026 & -- & T & \cite{Ludewig2012} \\
     & 138.25 & 0.15 & -- & T & \cite{Ludewig2012} \\
     & 219.7 & 1.7 & -- & T & \cite{Ludewig2012} \\
     & 292.7 & 27.5 & $320.2^{\mathrm{C}}$ & T & \cite{Ludewig2012,Goosen2011} \\
     & 37.2(3) & $3.6(4)^{\mathrm{L}}$ & -- & L & \cite{Ludewig2012} \\
     & 102.1(1) & $0.4(1)^{\mathrm{L}}$ & -- & L & \cite{Ludewig2012} \\
     & 138.2(1) & $1.1(1)^{\mathrm{L}}$ & -- & L & \cite{Ludewig2012} \\
     & 219.1(1) & $3.5(5)^{\mathrm{L}}$ & -- & L & \cite{Ludewig2012} \\
     & 292.3(4) & $11.5(2)^{\mathrm{L}}$ & -- & L & \cite{Ludewig2012} \\
    \hline\hline
    \end{tabular*}

    \par\vspace{3pt}
    \begin{minipage}{0.98\columnwidth}
    \scriptsize
    Types: S, experimental scattering parameters;
    L, loss spectroscopy; T, coupled-channel theory;
    F, cloud-size fit; H, cloud-size fit with $B_{\rm res}$
    and $\Delta B$ fixed to theory.
    In L rows, $B_{\rm res}$ denotes the loss-feature position
    and $\mathrm{L}$ on $\Delta B$ marks a loss width, not a
    scattering width.
    Zero-crossing superscripts: M, measured; F, fit-derived;
    C, calculated. The $320.2\,\mathrm{G}$ entry is obtained
    from the coupled-channel scattering-length parametrization.
    All fields and widths are in G; --, not reported.
    Repeated entries are different determinations of the same
    resonance. Fit-output digits do not specify experimental
    precision.
    \end{minipage}
\end{table}
\end{document}